\documentclass[sigconf,screen,nonacm]{acmart}

\usepackage{graphicx}
\usepackage{url}
\usepackage{xurl}
\usepackage{fancyvrb}
\usepackage{listings}

\newcommand{\linkMsgpackJavaIssue}{\url{https://github.com/msgpack/msgpack-java/issues/657}}
\newcommand{\linkMsgpackGoIssue}{\url{https://github.com/vmihailenco/msgpack/issues/401}}
\newcommand{\linkCelAdvisory}{\url{https://github.com/cel-rust/cel-rust/security/advisories/GHSA-w5mq-phvp-8pqm}}
\newcommand{\linkYamlRelease}{\url{https://github.com/eemeli/yaml/releases/tag/v2.9.0}}
\newcommand{\linkNetworkntIssue}{\url{https://github.com/networknt/json-schema-validator/issues/1276}}
\newcommand{\linkNetworkntPullRequest}{\url{https://github.com/networknt/json-schema-validator/pull/1289}}
\newcommand{\linkNetworkntRelease}{\url{https://github.com/networknt/json-schema-validator/releases/tag/3.0.9}}
\newcommand{\linkKryoCommit}{\url{https://github.com/EsotericSoftware/kryo/commit/39294ec1}}
\newcommand{\linkKryoDocumentation}{\url{https://github.com/EsotericSoftware/kryo\#stack-size}}
\newcommand{\linkSmolTomlCommit}{\url{https://github.com/squirrelchat/smol-toml/commit/99102aa57fc932f760ea9c15b4cf1c181f952d24}}
\newcommand{\linkMarkedPullRequest}{\url{https://github.com/markedjs/marked/pull/4082}}
\newcommand{\linkMarkedRelease}{\url{https://github.com/markedjs/marked/releases/tag/v18.1.1}}
\newcommand{\linkFontboxIssue}{\url{https://issues.apache.org/jira/browse/PDFBOX-6231}}

\newcommand{\Ecosystems}{Java, Python, JavaScript, Go, .NET, Rust and PHP}
\newcommand{\NPayloads}{620}  
\newcommand{\NLoaders}{240}  
\newcommand{\NSetupFailures}{2}  
\newcommand{\NExecutedPayloads}{618}  
\newcommand{\NExecutedLoaders}{238}  
\newcommand{\NFormats}{24}  
\newcommand{\NEcosystems}{7}

\newcommand{\NLoadersNuGet}{31}
\newcommand{\NLoadersRust}{81}
\newcommand{\NLoadersPHP}{35}
\newcommand{\NSOE}{113}
\newcommand{\NOOM}{72}
\newcommand{\NBlowout}{25}
\newcommand{\NTimeout}{238}
\newcommand{\NDomain}{170}  

\newcommand{\PctDomainMaven}{22.2}  
\newcommand{\PctDomainPyPI}{24.6}  
\newcommand{\PctDomainNpm}{20.0}  
\newcommand{\PctDomainGo}{23.4}  
\newcommand{\PctDomainNuGet}{41.2}  
\newcommand{\PctDomainRust}{33.0}  
\newcommand{\PctDomainPHP}{26.2}  
\newcommand{\NBlowDomain}{5}  
\newcommand{\NExhaust}{210}  
\newcommand{\NExhLoaders}{123}  
\newcommand{\NExhFormats}{23}  
\newcommand{\NDomBound}{142}
\newcommand{\NDomCycle}{3}
\newcommand{\NDomVerdict}{3}
\newcommand{\NDomInvalid}{3}
\newcommand{\NDomUnknown}{19}

\newcommand{\NReported}{19}  
\newcommand{\NReportedProjects}{14}
\newcommand{\NNotSent}{11}  
\newcommand{\NAcceptedVuln}{4}

\newcommand{\NAccepted}{4}

\newcommand{\NContested}{4}

\newcommand{\NDuplicate}{1}

\newcommand{\NNoResponse}{6}

\newcommand{\NResponded}{13}

\newcommand{\NBugAccepted}{10}  
\newcommand{\NContestedBugAccepted}{2}

\expandafter\def\csname nsig-all-SOE\endcsname{113}
\expandafter\def\csname nsig-mvn-SOE\endcsname{30}
\expandafter\def\csname nsig-pypi-SOE\endcsname{23}
\expandafter\def\csname nsig-npm-SOE\endcsname{11}
\expandafter\def\csname nsig-go-SOE\endcsname{0}
\expandafter\def\csname nsig-nuget-SOE\endcsname{10}
\expandafter\def\csname nsig-rust-SOE\endcsname{37}
\expandafter\def\csname nsig-php-SOE\endcsname{2}
\expandafter\def\csname nsig-all-OOM\endcsname{72}
\expandafter\def\csname nsig-mvn-OOM\endcsname{3}
\expandafter\def\csname nsig-pypi-OOM\endcsname{0}
\expandafter\def\csname nsig-npm-OOM\endcsname{0}
\expandafter\def\csname nsig-go-OOM\endcsname{4}
\expandafter\def\csname nsig-nuget-OOM\endcsname{0}
\expandafter\def\csname nsig-rust-OOM\endcsname{18}
\expandafter\def\csname nsig-php-OOM\endcsname{47}
\expandafter\def\csname nsig-all-Blowout\endcsname{25}
\expandafter\def\csname nsig-mvn-Blowout\endcsname{4}
\expandafter\def\csname nsig-pypi-Blowout\endcsname{6}
\expandafter\def\csname nsig-npm-Blowout\endcsname{1}
\expandafter\def\csname nsig-go-Blowout\endcsname{4}
\expandafter\def\csname nsig-nuget-Blowout\endcsname{0}
\expandafter\def\csname nsig-rust-Blowout\endcsname{8}
\expandafter\def\csname nsig-php-Blowout\endcsname{2}
\expandafter\def\csname nsig-all-Timeout\endcsname{238}
\expandafter\def\csname nsig-mvn-Timeout\endcsname{54}
\expandafter\def\csname nsig-pypi-Timeout\endcsname{20}
\expandafter\def\csname nsig-npm-Timeout\endcsname{28}
\expandafter\def\csname nsig-go-Timeout\endcsname{51}
\expandafter\def\csname nsig-nuget-Timeout\endcsname{8}
\expandafter\def\csname nsig-rust-Timeout\endcsname{69}
\expandafter\def\csname nsig-php-Timeout\endcsname{8}
\expandafter\def\csname nsig-all-Domain\endcsname{170}
\expandafter\def\csname nsig-mvn-Domain\endcsname{26}
\expandafter\def\csname nsig-pypi-Domain\endcsname{16}
\expandafter\def\csname nsig-npm-Domain\endcsname{10}
\expandafter\def\csname nsig-go-Domain\endcsname{18}
\expandafter\def\csname nsig-nuget-Domain\endcsname{14}
\expandafter\def\csname nsig-rust-Domain\endcsname{65}
\expandafter\def\csname nsig-php-Domain\endcsname{21}
\expandafter\def\csname nsig-all-Other\endcsname{2}
\expandafter\def\csname nsig-mvn-Other\endcsname{0}
\expandafter\def\csname nsig-pypi-Other\endcsname{0}
\expandafter\def\csname nsig-npm-Other\endcsname{0}
\expandafter\def\csname nsig-go-Other\endcsname{0}
\expandafter\def\csname nsig-nuget-Other\endcsname{2}
\expandafter\def\csname nsig-rust-Other\endcsname{0}
\expandafter\def\csname nsig-php-Other\endcsname{0}
\expandafter\def\csname nsig-mvn-Total\endcsname{117}
\expandafter\def\csname nsig-pypi-Total\endcsname{65}
\expandafter\def\csname nsig-npm-Total\endcsname{50}
\expandafter\def\csname nsig-go-Total\endcsname{77}
\expandafter\def\csname nsig-nuget-Total\endcsname{34}
\expandafter\def\csname nsig-rust-Total\endcsname{197}
\expandafter\def\csname nsig-php-Total\endcsname{80}
\expandafter\def\csname nsig-all-Total\endcsname{620}
\expandafter\def\csname ndom-all-Bound\endcsname{142}
\expandafter\def\csname ndom-mvn-Bound\endcsname{22}
\expandafter\def\csname ndom-pypi-Bound\endcsname{7}
\expandafter\def\csname ndom-npm-Bound\endcsname{10}
\expandafter\def\csname ndom-go-Bound\endcsname{17}
\expandafter\def\csname ndom-nuget-Bound\endcsname{0}
\expandafter\def\csname ndom-rust-Bound\endcsname{65}
\expandafter\def\csname ndom-php-Bound\endcsname{21}
\expandafter\def\csname ndom-all-Cycle\endcsname{3}
\expandafter\def\csname ndom-mvn-Cycle\endcsname{2}
\expandafter\def\csname ndom-pypi-Cycle\endcsname{1}
\expandafter\def\csname ndom-npm-Cycle\endcsname{0}
\expandafter\def\csname ndom-go-Cycle\endcsname{0}
\expandafter\def\csname ndom-nuget-Cycle\endcsname{0}
\expandafter\def\csname ndom-rust-Cycle\endcsname{0}
\expandafter\def\csname ndom-php-Cycle\endcsname{0}
\expandafter\def\csname ndom-all-Verdict\endcsname{3}
\expandafter\def\csname ndom-mvn-Verdict\endcsname{1}
\expandafter\def\csname ndom-pypi-Verdict\endcsname{2}
\expandafter\def\csname ndom-npm-Verdict\endcsname{0}
\expandafter\def\csname ndom-go-Verdict\endcsname{0}
\expandafter\def\csname ndom-nuget-Verdict\endcsname{0}
\expandafter\def\csname ndom-rust-Verdict\endcsname{0}
\expandafter\def\csname ndom-php-Verdict\endcsname{0}
\expandafter\def\csname ndom-all-Invalid\endcsname{3}
\expandafter\def\csname ndom-mvn-Invalid\endcsname{1}
\expandafter\def\csname ndom-pypi-Invalid\endcsname{1}
\expandafter\def\csname ndom-npm-Invalid\endcsname{0}
\expandafter\def\csname ndom-go-Invalid\endcsname{1}
\expandafter\def\csname ndom-nuget-Invalid\endcsname{0}
\expandafter\def\csname ndom-rust-Invalid\endcsname{0}
\expandafter\def\csname ndom-php-Invalid\endcsname{0}
\expandafter\def\csname ndom-all-Unknown\endcsname{19}
\expandafter\def\csname ndom-mvn-Unknown\endcsname{0}
\expandafter\def\csname ndom-pypi-Unknown\endcsname{5}
\expandafter\def\csname ndom-npm-Unknown\endcsname{0}
\expandafter\def\csname ndom-go-Unknown\endcsname{0}
\expandafter\def\csname ndom-nuget-Unknown\endcsname{14}
\expandafter\def\csname ndom-rust-Unknown\endcsname{0}
\expandafter\def\csname ndom-php-Unknown\endcsname{0}
\expandafter\def\csname ndom-mvn-Total\endcsname{26}
\expandafter\def\csname ndom-pypi-Total\endcsname{16}
\expandafter\def\csname ndom-npm-Total\endcsname{10}
\expandafter\def\csname ndom-go-Total\endcsname{18}
\expandafter\def\csname ndom-nuget-Total\endcsname{14}
\expandafter\def\csname ndom-rust-Total\endcsname{65}
\expandafter\def\csname ndom-php-Total\endcsname{21}
\expandafter\def\csname ndom-all-Total\endcsname{170}
\expandafter\def\csname nprov-all-Ttt\endcsname{334}
\expandafter\def\csname nprov-mvn-Ttt\endcsname{81}
\expandafter\def\csname nprov-pypi-Ttt\endcsname{3}
\expandafter\def\csname nprov-npm-Ttt\endcsname{28}
\expandafter\def\csname nprov-go-Ttt\endcsname{35}
\expandafter\def\csname nprov-nuget-Ttt\endcsname{26}
\expandafter\def\csname nprov-rust-Ttt\endcsname{102}
\expandafter\def\csname nprov-php-Ttt\endcsname{59}
\expandafter\def\csname nprov-all-Ported\endcsname{222}
\expandafter\def\csname nprov-mvn-Ported\endcsname{4}
\expandafter\def\csname nprov-pypi-Ported\endcsname{44}
\expandafter\def\csname nprov-npm-Ported\endcsname{12}
\expandafter\def\csname nprov-go-Ported\endcsname{39}
\expandafter\def\csname nprov-nuget-Ported\endcsname{7}
\expandafter\def\csname nprov-rust-Ported\endcsname{95}
\expandafter\def\csname nprov-php-Ported\endcsname{21}
\expandafter\def\csname nprov-all-Manual\endcsname{64}
\expandafter\def\csname nprov-mvn-Manual\endcsname{32}
\expandafter\def\csname nprov-pypi-Manual\endcsname{18}
\expandafter\def\csname nprov-npm-Manual\endcsname{10}
\expandafter\def\csname nprov-go-Manual\endcsname{3}
\expandafter\def\csname nprov-nuget-Manual\endcsname{1}
\expandafter\def\csname nprov-rust-Manual\endcsname{0}
\expandafter\def\csname nprov-php-Manual\endcsname{0}
\expandafter\def\csname nprov-mvn-Total\endcsname{117}
\expandafter\def\csname nprov-pypi-Total\endcsname{65}
\expandafter\def\csname nprov-npm-Total\endcsname{50}
\expandafter\def\csname nprov-go-Total\endcsname{77}
\expandafter\def\csname nprov-nuget-Total\endcsname{34}
\expandafter\def\csname nprov-rust-Total\endcsname{197}
\expandafter\def\csname nprov-php-Total\endcsname{80}
\expandafter\def\csname nprov-all-Total\endcsname{620}
\expandafter\def\csname nsigfmt-ASN1-SOE\endcsname{3}
\expandafter\def\csname nsigfmt-ASN1-OOM\endcsname{1}
\expandafter\def\csname nsigfmt-ASN1-Blowout\endcsname{0}
\expandafter\def\csname nsigfmt-ASN1-Timeout\endcsname{17}
\expandafter\def\csname nsigfmt-ASN1-Domain\endcsname{23}
\expandafter\def\csname nsigfmt-ASN1-Other\endcsname{0}
\expandafter\def\csname nsigfmt-ASN1-Total\endcsname{44}
\expandafter\def\csname nsigfmt-CBOR-SOE\endcsname{2}
\expandafter\def\csname nsigfmt-CBOR-OOM\endcsname{2}
\expandafter\def\csname nsigfmt-CBOR-Blowout\endcsname{1}
\expandafter\def\csname nsigfmt-CBOR-Timeout\endcsname{13}
\expandafter\def\csname nsigfmt-CBOR-Domain\endcsname{26}
\expandafter\def\csname nsigfmt-CBOR-Other\endcsname{0}
\expandafter\def\csname nsigfmt-CBOR-Total\endcsname{44}
\expandafter\def\csname nsigfmt-EL-SOE\endcsname{13}
\expandafter\def\csname nsigfmt-EL-OOM\endcsname{3}
\expandafter\def\csname nsigfmt-EL-Blowout\endcsname{0}
\expandafter\def\csname nsigfmt-EL-Timeout\endcsname{10}
\expandafter\def\csname nsigfmt-EL-Domain\endcsname{12}
\expandafter\def\csname nsigfmt-EL-Other\endcsname{0}
\expandafter\def\csname nsigfmt-EL-Total\endcsname{38}
\expandafter\def\csname nsigfmt-GraphQL-SOE\endcsname{2}
\expandafter\def\csname nsigfmt-GraphQL-OOM\endcsname{1}
\expandafter\def\csname nsigfmt-GraphQL-Blowout\endcsname{0}
\expandafter\def\csname nsigfmt-GraphQL-Timeout\endcsname{16}
\expandafter\def\csname nsigfmt-GraphQL-Domain\endcsname{9}
\expandafter\def\csname nsigfmt-GraphQL-Other\endcsname{0}
\expandafter\def\csname nsigfmt-GraphQL-Total\endcsname{28}
\expandafter\def\csname nsigfmt-HOCON-SOE\endcsname{5}
\expandafter\def\csname nsigfmt-HOCON-OOM\endcsname{2}
\expandafter\def\csname nsigfmt-HOCON-Blowout\endcsname{2}
\expandafter\def\csname nsigfmt-HOCON-Timeout\endcsname{2}
\expandafter\def\csname nsigfmt-HOCON-Domain\endcsname{2}
\expandafter\def\csname nsigfmt-HOCON-Other\endcsname{0}
\expandafter\def\csname nsigfmt-HOCON-Total\endcsname{13}
\expandafter\def\csname nsigfmt-Ion-SOE\endcsname{6}
\expandafter\def\csname nsigfmt-Ion-OOM\endcsname{0}
\expandafter\def\csname nsigfmt-Ion-Blowout\endcsname{0}
\expandafter\def\csname nsigfmt-Ion-Timeout\endcsname{11}
\expandafter\def\csname nsigfmt-Ion-Domain\endcsname{3}
\expandafter\def\csname nsigfmt-Ion-Other\endcsname{0}
\expandafter\def\csname nsigfmt-Ion-Total\endcsname{20}
\expandafter\def\csname nsigfmt-json-ld-SOE\endcsname{10}
\expandafter\def\csname nsigfmt-json-ld-OOM\endcsname{1}
\expandafter\def\csname nsigfmt-json-ld-Blowout\endcsname{0}
\expandafter\def\csname nsigfmt-json-ld-Timeout\endcsname{8}
\expandafter\def\csname nsigfmt-json-ld-Domain\endcsname{2}
\expandafter\def\csname nsigfmt-json-ld-Other\endcsname{0}
\expandafter\def\csname nsigfmt-json-ld-Total\endcsname{21}
\expandafter\def\csname nsigfmt-JSON5-SOE\endcsname{2}
\expandafter\def\csname nsigfmt-JSON5-OOM\endcsname{1}
\expandafter\def\csname nsigfmt-JSON5-Blowout\endcsname{0}
\expandafter\def\csname nsigfmt-JSON5-Timeout\endcsname{4}
\expandafter\def\csname nsigfmt-JSON5-Domain\endcsname{1}
\expandafter\def\csname nsigfmt-JSON5-Other\endcsname{0}
\expandafter\def\csname nsigfmt-JSON5-Total\endcsname{8}
\expandafter\def\csname nsigfmt-JSONSchema-SOE\endcsname{14}
\expandafter\def\csname nsigfmt-JSONSchema-OOM\endcsname{10}
\expandafter\def\csname nsigfmt-JSONSchema-Blowout\endcsname{10}
\expandafter\def\csname nsigfmt-JSONSchema-Timeout\endcsname{11}
\expandafter\def\csname nsigfmt-JSONSchema-Domain\endcsname{5}
\expandafter\def\csname nsigfmt-JSONSchema-Other\endcsname{0}
\expandafter\def\csname nsigfmt-JSONSchema-Total\endcsname{50}
\expandafter\def\csname nsigfmt-Kryo-SOE\endcsname{3}
\expandafter\def\csname nsigfmt-Kryo-OOM\endcsname{0}
\expandafter\def\csname nsigfmt-Kryo-Blowout\endcsname{1}
\expandafter\def\csname nsigfmt-Kryo-Timeout\endcsname{0}
\expandafter\def\csname nsigfmt-Kryo-Domain\endcsname{0}
\expandafter\def\csname nsigfmt-Kryo-Other\endcsname{0}
\expandafter\def\csname nsigfmt-Kryo-Total\endcsname{4}
\expandafter\def\csname nsigfmt-Markdown-SOE\endcsname{2}
\expandafter\def\csname nsigfmt-Markdown-OOM\endcsname{10}
\expandafter\def\csname nsigfmt-Markdown-Blowout\endcsname{2}
\expandafter\def\csname nsigfmt-Markdown-Timeout\endcsname{22}
\expandafter\def\csname nsigfmt-Markdown-Domain\endcsname{1}
\expandafter\def\csname nsigfmt-Markdown-Other\endcsname{0}
\expandafter\def\csname nsigfmt-Markdown-Total\endcsname{37}
\expandafter\def\csname nsigfmt-MessagePack-SOE\endcsname{5}
\expandafter\def\csname nsigfmt-MessagePack-OOM\endcsname{4}
\expandafter\def\csname nsigfmt-MessagePack-Blowout\endcsname{0}
\expandafter\def\csname nsigfmt-MessagePack-Timeout\endcsname{7}
\expandafter\def\csname nsigfmt-MessagePack-Domain\endcsname{11}
\expandafter\def\csname nsigfmt-MessagePack-Other\endcsname{0}
\expandafter\def\csname nsigfmt-MessagePack-Total\endcsname{27}
\expandafter\def\csname nsigfmt-ODF-SOE\endcsname{0}
\expandafter\def\csname nsigfmt-ODF-OOM\endcsname{0}
\expandafter\def\csname nsigfmt-ODF-Blowout\endcsname{0}
\expandafter\def\csname nsigfmt-ODF-Timeout\endcsname{10}
\expandafter\def\csname nsigfmt-ODF-Domain\endcsname{0}
\expandafter\def\csname nsigfmt-ODF-Other\endcsname{0}
\expandafter\def\csname nsigfmt-ODF-Total\endcsname{10}
\expandafter\def\csname nsigfmt-OOXML-SOE\endcsname{5}
\expandafter\def\csname nsigfmt-OOXML-OOM\endcsname{5}
\expandafter\def\csname nsigfmt-OOXML-Blowout\endcsname{0}
\expandafter\def\csname nsigfmt-OOXML-Timeout\endcsname{8}
\expandafter\def\csname nsigfmt-OOXML-Domain\endcsname{4}
\expandafter\def\csname nsigfmt-OOXML-Other\endcsname{0}
\expandafter\def\csname nsigfmt-OOXML-Total\endcsname{22}
\expandafter\def\csname nsigfmt-PDF-SOE\endcsname{2}
\expandafter\def\csname nsigfmt-PDF-OOM\endcsname{4}
\expandafter\def\csname nsigfmt-PDF-Blowout\endcsname{0}
\expandafter\def\csname nsigfmt-PDF-Timeout\endcsname{11}
\expandafter\def\csname nsigfmt-PDF-Domain\endcsname{5}
\expandafter\def\csname nsigfmt-PDF-Other\endcsname{0}
\expandafter\def\csname nsigfmt-PDF-Total\endcsname{22}
\expandafter\def\csname nsigfmt-Pickle-SOE\endcsname{2}
\expandafter\def\csname nsigfmt-Pickle-OOM\endcsname{0}
\expandafter\def\csname nsigfmt-Pickle-Blowout\endcsname{0}
\expandafter\def\csname nsigfmt-Pickle-Timeout\endcsname{5}
\expandafter\def\csname nsigfmt-Pickle-Domain\endcsname{0}
\expandafter\def\csname nsigfmt-Pickle-Other\endcsname{0}
\expandafter\def\csname nsigfmt-Pickle-Total\endcsname{7}
\expandafter\def\csname nsigfmt-Protobuf-SOE\endcsname{5}
\expandafter\def\csname nsigfmt-Protobuf-OOM\endcsname{1}
\expandafter\def\csname nsigfmt-Protobuf-Blowout\endcsname{0}
\expandafter\def\csname nsigfmt-Protobuf-Timeout\endcsname{7}
\expandafter\def\csname nsigfmt-Protobuf-Domain\endcsname{8}
\expandafter\def\csname nsigfmt-Protobuf-Other\endcsname{0}
\expandafter\def\csname nsigfmt-Protobuf-Total\endcsname{21}
\expandafter\def\csname nsigfmt-Regex-SOE\endcsname{2}
\expandafter\def\csname nsigfmt-Regex-OOM\endcsname{5}
\expandafter\def\csname nsigfmt-Regex-Blowout\endcsname{0}
\expandafter\def\csname nsigfmt-Regex-Timeout\endcsname{3}
\expandafter\def\csname nsigfmt-Regex-Domain\endcsname{7}
\expandafter\def\csname nsigfmt-Regex-Other\endcsname{0}
\expandafter\def\csname nsigfmt-Regex-Total\endcsname{17}
\expandafter\def\csname nsigfmt-SVG-SOE\endcsname{2}
\expandafter\def\csname nsigfmt-SVG-OOM\endcsname{3}
\expandafter\def\csname nsigfmt-SVG-Blowout\endcsname{0}
\expandafter\def\csname nsigfmt-SVG-Timeout\endcsname{13}
\expandafter\def\csname nsigfmt-SVG-Domain\endcsname{5}
\expandafter\def\csname nsigfmt-SVG-Other\endcsname{1}
\expandafter\def\csname nsigfmt-SVG-Total\endcsname{24}
\expandafter\def\csname nsigfmt-Templating-SOE\endcsname{10}
\expandafter\def\csname nsigfmt-Templating-OOM\endcsname{8}
\expandafter\def\csname nsigfmt-Templating-Blowout\endcsname{3}
\expandafter\def\csname nsigfmt-Templating-Timeout\endcsname{27}
\expandafter\def\csname nsigfmt-Templating-Domain\endcsname{7}
\expandafter\def\csname nsigfmt-Templating-Other\endcsname{0}
\expandafter\def\csname nsigfmt-Templating-Total\endcsname{55}
\expandafter\def\csname nsigfmt-TOML-SOE\endcsname{5}
\expandafter\def\csname nsigfmt-TOML-OOM\endcsname{2}
\expandafter\def\csname nsigfmt-TOML-Blowout\endcsname{0}
\expandafter\def\csname nsigfmt-TOML-Timeout\endcsname{7}
\expandafter\def\csname nsigfmt-TOML-Domain\endcsname{7}
\expandafter\def\csname nsigfmt-TOML-Other\endcsname{0}
\expandafter\def\csname nsigfmt-TOML-Total\endcsname{21}
\expandafter\def\csname nsigfmt-TTF-SOE\endcsname{1}
\expandafter\def\csname nsigfmt-TTF-OOM\endcsname{3}
\expandafter\def\csname nsigfmt-TTF-Blowout\endcsname{2}
\expandafter\def\csname nsigfmt-TTF-Timeout\endcsname{3}
\expandafter\def\csname nsigfmt-TTF-Domain\endcsname{10}
\expandafter\def\csname nsigfmt-TTF-Other\endcsname{1}
\expandafter\def\csname nsigfmt-TTF-Total\endcsname{20}
\expandafter\def\csname nsigfmt-XSLT-XPath-SOE\endcsname{10}
\expandafter\def\csname nsigfmt-XSLT-XPath-OOM\endcsname{0}
\expandafter\def\csname nsigfmt-XSLT-XPath-Blowout\endcsname{0}
\expandafter\def\csname nsigfmt-XSLT-XPath-Timeout\endcsname{4}
\expandafter\def\csname nsigfmt-XSLT-XPath-Domain\endcsname{5}
\expandafter\def\csname nsigfmt-XSLT-XPath-Other\endcsname{0}
\expandafter\def\csname nsigfmt-XSLT-XPath-Total\endcsname{19}
\expandafter\def\csname nsigfmt-YAML-SOE\endcsname{2}
\expandafter\def\csname nsigfmt-YAML-OOM\endcsname{6}
\expandafter\def\csname nsigfmt-YAML-Blowout\endcsname{4}
\expandafter\def\csname nsigfmt-YAML-Timeout\endcsname{19}
\expandafter\def\csname nsigfmt-YAML-Domain\endcsname{17}
\expandafter\def\csname nsigfmt-YAML-Other\endcsname{0}
\expandafter\def\csname nsigfmt-YAML-Total\endcsname{48}
\expandafter\def\csname nout-AcceptedVuln-cases\endcsname{4}
\expandafter\def\csname nout-AcceptedVuln-projects\endcsname{3}
\expandafter\def\csname nout-AcceptedVuln-bug\endcsname{4}
\expandafter\def\csname nout-Accepted-cases\endcsname{4}
\expandafter\def\csname nout-Accepted-projects\endcsname{4}
\expandafter\def\csname nout-Accepted-bug\endcsname{4}
\expandafter\def\csname nout-Contested-cases\endcsname{4}
\expandafter\def\csname nout-Contested-projects\endcsname{3}
\expandafter\def\csname nout-Contested-bug\endcsname{2}
\expandafter\def\csname nout-Duplicate-cases\endcsname{1}
\expandafter\def\csname nout-Duplicate-projects\endcsname{1}
\expandafter\def\csname nout-Duplicate-bug\endcsname{0}
\expandafter\def\csname nout-NoResponse-cases\endcsname{6}
\expandafter\def\csname nout-NoResponse-projects\endcsname{4}
\expandafter\def\csname nout-NoResponse-bug\endcsname{0}
\expandafter\def\csname ndc-One-cases\endcsname{2}
\expandafter\def\csname ndc-One-bug\endcsname{2}
\expandafter\def\csname ndc-One-AcceptedVuln\endcsname{2}
\expandafter\def\csname ndc-One-Accepted\endcsname{0}
\expandafter\def\csname ndc-One-Contested\endcsname{0}
\expandafter\def\csname ndc-One-Duplicate\endcsname{0}
\expandafter\def\csname ndc-One-NoResponse\endcsname{0}
\expandafter\def\csname ndc-Two-cases\endcsname{2}
\expandafter\def\csname ndc-Two-bug\endcsname{2}
\expandafter\def\csname ndc-Two-AcceptedVuln\endcsname{0}
\expandafter\def\csname ndc-Two-Accepted\endcsname{1}
\expandafter\def\csname ndc-Two-Contested\endcsname{1}
\expandafter\def\csname ndc-Two-Duplicate\endcsname{0}
\expandafter\def\csname ndc-Two-NoResponse\endcsname{0}
\expandafter\def\csname ndc-Three-cases\endcsname{10}
\expandafter\def\csname ndc-Three-bug\endcsname{3}
\expandafter\def\csname ndc-Three-AcceptedVuln\endcsname{1}
\expandafter\def\csname ndc-Three-Accepted\endcsname{2}
\expandafter\def\csname ndc-Three-Contested\endcsname{0}
\expandafter\def\csname ndc-Three-Duplicate\endcsname{1}
\expandafter\def\csname ndc-Three-NoResponse\endcsname{6}
\expandafter\def\csname ndc-Four-cases\endcsname{5}
\expandafter\def\csname ndc-Four-bug\endcsname{3}
\expandafter\def\csname ndc-Four-AcceptedVuln\endcsname{1}
\expandafter\def\csname ndc-Four-Accepted\endcsname{1}
\expandafter\def\csname ndc-Four-Contested\endcsname{3}
\expandafter\def\csname ndc-Four-Duplicate\endcsname{0}
\expandafter\def\csname ndc-Four-NoResponse\endcsname{0}
\expandafter\def\csname ndc-All-AcceptedVuln\endcsname{4}
\expandafter\def\csname ndc-All-Accepted\endcsname{4}
\expandafter\def\csname ndc-All-Contested\endcsname{4}
\expandafter\def\csname ndc-All-Duplicate\endcsname{1}
\expandafter\def\csname ndc-All-NoResponse\endcsname{6}
\expandafter\def\csname ndc-All-cases\endcsname{19}
\expandafter\def\csname ndc-All-bug\endcsname{10}
\newcommand{\NSig}[2]{\csname nsig-#1-#2\endcsname}
\newcommand{\NDom}[2]{\csname ndom-#1-#2\endcsname}
\newcommand{\NSigFmt}[2]{\csname nsigfmt-#1-#2\endcsname}
\newcommand{\NOut}[2]{\csname nout-#1-#2\endcsname}
\newcommand{\NDc}[2]{\csname ndc-#1-#2\endcsname}
\newcommand{\NProv}[2]{\csname nprov-#1-#2\endcsname}

\setcopyright{none}
\acmDOI{}
\acmISBN{}

\begin{document}
\title{Lost in Traversals: Uncontrolled Resource Consumption in the Wild}

\author{Shawn Rasheed}
\email{shawn.rasheed@vuw.ac.nz}
\affiliation{%
	\institution{Victoria University of Wellington}
	\city{Wellington}
	\country{New Zealand}
}

\author{Elliott Wen}
\email{elliott.wen@auckland.ac.nz}
\affiliation{%
	\institution{University of Auckland}
	\city{Auckland}
	\country{New Zealand}
}

\author{Chenye Ni}
\email{cni586@aucklanduni.ac.nz}
\affiliation{%
	\institution{University of Auckland}
	\city{Auckland}
	\country{New Zealand}
}

\author{Jens Dietrich}
\email{jens.dietrich@vuw.ac.nz}
\affiliation{%
	\institution{Victoria University of Wellington}
	\city{Wellington}
	\country{New Zealand}
}

\begin{abstract}
Small structured inputs can exhaust the resources of the applications that load them. Deep nesting consumes stack space, while shared references cause repeated work. Declared lengths can trigger allocations far larger than the encoded input. Existing guards address some of these cases, but their coverage varies across input paths and implementations. 
Responsibility for bounding this cost is often unclear. Loader libraries often defer it to downstream clients by requiring trusted input. Clients can find it difficult to assess resource demands without first attempting to load the input. 
This can leave clients responsible for bounding a cost they cannot readily assess without incurring it. 
When neither party enforces an effective bound, processing may reach a platform backstop, such as the JVM raising a stack-overflow error, or crash the process. The resulting failures can enable denial-of-service attacks.

We study \NLoaders{} loaders for \NFormats{} format groups in \NEcosystems{} ecosystems (\Ecosystems). Our workflow combines Topology--Traversal--Trigger static analysis, LLM-assisted payload construction, porting, bounded execution, and human review. Four input shapes guide the experiments: depth, width, aliasing, and declared length. The \NPayloads{} attempts yield \NExhaust{} resource-exhaustion cases: \NSOE{} stack overflows, \NBlowout{} time blowups, and \NOOM{} memory exhaustions. We find guards that cover only one shape or one path to an expensive operation. Some loaders also perform excessive work before returning a validation error. We reported \NReported{} cases upstream; \NBugAccepted{} were accepted as defects, including \NAcceptedVuln{} as vulnerabilities. The results show why resource testing must examine both failures and refusals, and distinguish enabled library guards from runtime limits and application containment.
\end{abstract}

\renewcommand{\shortauthors}{Rasheed et al.}

\ccsdesc[500]{Security and privacy~Software security engineering}
\ccsdesc[300]{Security and privacy~Denial-of-service attacks}
\keywords{denial of service, resource exhaustion, parsing, static analysis,
large language models, vulnerability disclosure}

\maketitle
\hypersetup{
  pdftitle={Lost in Traversals: Uncontrolled Resource Consumption in the Wild},
  pdfauthor={Shawn Rasheed; Elliott Wen; Chenye Ni; Jens Dietrich}
}

\section{Introduction}
\label{sec:intro}

Applications use libraries to load structured data from files, messages, and network requests. A small input can still be expensive to process. Deep nesting can exhaust the call stack. Shared references can cause repeated expansion. A short binary header can request an allocation far larger than the input. When an attacker can reach these paths, the result can be a denial of service.

These mechanisms are well known, but their treatment varies across libraries and runtimes. One loader may reject a payload with a documented limit. Another may rely on a runtime exception. A third may continue until it exhausts memory or the available time. Even within one library, a guard may protect one path while leaving another path to the same expensive operation open. Understanding these differences requires examining both failures and refusals.

Prior work describes the code structure behind repeated traversals of composite objects~\cite{dietrich2017evil,rasheed2021caught}. The Topology--Traversal--Trigger (TTT) model identifies a composite type, recursive descent over that type, and a path from a public entry point to the traversal. It provides useful leads, but a static finding is not an executable payload. Constructing that payload requires knowledge of the format, its representation in the library, and the API that activates processing. The same input shape may also behave differently when ported to another ecosystem.

We combine TTT analysis, LLM-assisted coding, porting, and human review to study \NLoaders{} loaders for \NFormats{} format groups in \NEcosystems{} ecosystems: \Ecosystems. Four input shapes guide construction: depth, width, aliasing, and declared length. We build parameterised payloads and attempt to load them through the public APIs of the loader libraries being analysed. Each run increases the parameter until a fatal signal or a harness budget is reached. We record cost, exceptions, and refusals, then inspect traces and library controls before reporting a case upstream.

The study has three objectives:
\begin{itemize}
  \item \textbf{O1:} Characterise resource-exhaustion failures across formats, loaders, and ecosystems.
  \item \textbf{O2:} Explain which guards prevent expensive processing and which input paths remain exposed.
  \item \textbf{O3:} Document maintainer responses and the changes resulting from disclosure.
\end{itemize}

The \NPayloads{} attempts exposed \NExhaust{} resource-exhaustion failures in \NExhLoaders{} loaders: \NSOE{} stack overflows, \NBlowout{} time blowups, and \NOOM{} memory exhaustions. The remaining runs include guarded inputs, validation verdicts, malformed inputs, and runs that reached the deadline without an exhaustion signal. We reported \NReported{} cases to \NReportedProjects{} projects. Maintainers accepted \NBugAccepted{} as defects, including \NAcceptedVuln{} as vulnerabilities. Several accepted performance fixes while disputing the security implications.

Our contributions are:
\begin{itemize}
  \item A workflow that connects static findings, LLM-assisted payload construction, bounded execution, and human verification across ecosystems.
  \item A corpus of pinned loader versions, \NPayloads{} payload instances, execution reports, provenance links, and reviewed classifications.
  \item An empirical analysis of exhaustion mechanisms, guard coverage, and disclosure outcomes, including cases where rejection occurs only after expensive processing.
\end{itemize}

This paper is organised as follows:
In Section~\ref{sec:example} we discuss a YAML guard bypass as a motivating example. Section~\ref{sec:background} defines the input shapes, analysis model, and attacker scope. Section~\ref{sec:methods} presents the workflow. Section~\ref{sec:results} reports the findings. Sections~\ref{sec:discussion} and~\ref{sec:related} discuss their implications and related work.

\section{Motivating Example}
\label{sec:example}

Figure~\ref{fig:docs} shows three small YAML documents that exercise different paths in the npm package \emph{yaml} version 2.9.0 (\emph{eemeli/yaml}). The PoV calls its \texttt{YAML.parse()} API. They illustrate why a report must distinguish a loader's own guard from a runtime failure and from expensive work without an error.

\begin{figure}[ht]
\scriptsize
\begin{Verbatim}
(a) [[[[[[[[[[ ... ]]]]]]]]]]

(b) a0: &a0 [x]
    a1: &a1 [*a0, *a0]
    a2: &a2 [*a1, *a1]
    root: *a2
    
(c) %YAML 1.1
    ---
    a0: &a0 {k0: v}
    a1: &a1 {<<: [*a0, *a0]}
    a2: &a2 {<<: [*a1, *a1]}
\end{Verbatim}
\caption{YAML payloads for (a) depth, (b) alias expansion, and (c) merge-key expansion. Each family extends the shown pattern by adding levels.}
\Description{Three YAML snippets show nested arrays, repeated references to anchored sequences, and repeated references used as merge sources.}
\label{fig:docs}
\end{figure}

Document (a) nests sequences. Parsing descends once per level. At sufficient depth the runtime exhausts its stack. The library catches the stack-exhaustion error and reports a \texttt{YAMLParseError}.

Document (b) references each earlier value twice. Fully expanding the references doubles the work at each level. The library's default \texttt{maxAliasCount} setting rejects this pattern before expansion becomes expensive with an error message \texttt{"ReferenceError: Excessive alias count indicates a resource exhaustion attack"}.

Document (c) uses aliases as merge sources. In the studied library, the \texttt{\%YAML 1.1} directive enables merge keys by default.\footnote{YAML 1.2 replaced the YAML 1.1 type library with the core schema as the recommended default and removed the special \texttt{<<} merge key; see the specification's change notes: \url{https://yaml.org/spec/1.2.2/ext/changes/}. The studied library disables merge-key processing by default in YAML 1.2 mode.} This path bypasses the alias-expansion check in the studied version. Processing time doubles with each additional level until the run reaches its deadline.

The cases expose different behaviour in one loader: stack exhaustion reported as a typed error, early rejection by a guard, and a guard bypass with exponential work. A library-wide label would hide these differences. Our experiments therefore record the input family, entry point, configuration, and trace for each case.

\section{Background and Scope}
\label{sec:background}

\subsection{Resource Exhaustion}

Small inputs can require much more work than their size suggests. Algorithmic-complexity attacks exploit the gap between expected and worst-case processing costs. Crosby and Wallach~\cite{Crosby2003Complexity} showed how attacker-chosen keys can force repeated hash collisions. Inserting $n$ keys can then take quadratic rather than expected linear time. Their experiments demonstrated that low-bandwidth inputs could exhaust a server's CPU.

The \emph{billion laughs} attack (CVE-2003-1564) exploits XML entity expansion~\cite{cwe776}. A document defines an entity that repeatedly references an earlier entity, then repeats this pattern across several levels. With ten references at each of $n$ levels, the final expansion contains $10^n$ copies of the base value. A small, well-formed document can therefore require a large amount of memory and CPU time to expand. The declarations can be entirely internal to the document's DTD. Disabling external entity fetching alone does not prevent this form of attack.

Regular expression denial of service (ReDoS) exposes another source of excessive work. A backtracking engine may revisit matching choices many times before rejecting an input. For some patterns, matching takes polynomial or exponential time in the input length. Davis et al.~\cite{Davis208ImpactOfReDoS} documented such patterns across npm and PyPI packages. Related resource attacks also exploit traversals of compact, shared object graphs and reference expansion in YAML~\cite{dietrich2017evil,rasheed2019laughter,rasheed2021caught}.

We use \emph{loader} for a library that parses structured input or processes the resulting data. This includes validation, reference resolution, and document traversal. The \emph{consumer} is the application that invokes the library. We study stack exhaustion, excessive allocation, and superlinear processing time. These behaviours can threaten availability when an attacker controls input that reaches the relevant API. A failure in a standalone driver establishes resource cost at that API. Exploitability in an application also depends on reachability, configuration, and process isolation.

The weaknesses overlap. CWE-400 covers uncontrolled resource consumption~\cite{cwe400}. More specific classes include uncontrolled recursion (CWE-674)~\cite{cwe674}, asymmetric consumption (CWE-405)~\cite{cwe405}, inefficient algorithms (CWE-407)~\cite{cwe407}, and allocation without limits (CWE-770)~\cite{cwe770}. We report the observed mechanism and signal rather than assigning each case to one exclusive weakness class.

\subsection{Input Shapes}
\label{sec:shapes}

\begin{figure}[t]
  \centering
  \includegraphics[width=\columnwidth]{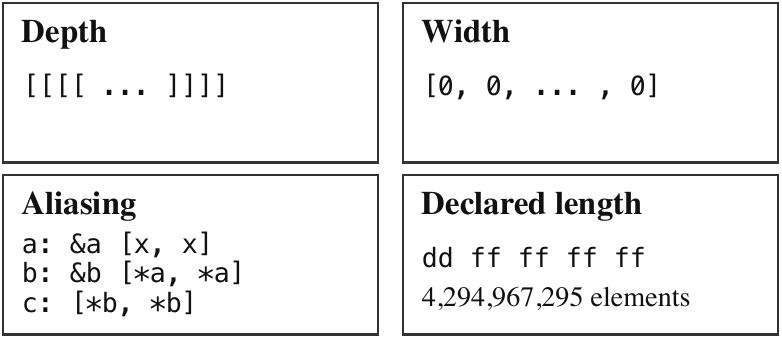}
  \caption{Four input shapes used to construct payload families. Depth and width grow the encoded structure. Aliasing reuses earlier values. A declared length can request a large allocation from a short header.}
  \Description{Four panels show nested arrays for depth, a flat array for width, a YAML alias chain, and a five-byte MessagePack array header declaring 4,294,967,295 elements.}
  \label{fig:shapes}
\end{figure}

Four input shapes guide payload construction (Figure~\ref{fig:shapes}). They describe how the attacker varies an input. They are not an exhaustive taxonomy of resource-exhaustion attacks.

\emph{Depth} increases nesting, such as arrays within arrays. Recursive processing can exhaust the stack even when the input is small. \emph{Width} increases the number of siblings or entries. It can increase heap use and expose repeated scans, such as a duplicate-key check that revisits all earlier entries for each insertion.

\emph{Aliasing} makes several references point to the same value. The encoded structure can remain small while repeated expansion or traversal takes exponential work. YAML anchors, HOCON substitutions, and composite font glyphs provide examples. \emph{Declared length} places an element count or byte length in a header. A loader that allocates from this value before checking the remaining input can exhaust memory. The MessagePack example in Figure~\ref{fig:shapes} contains only the header, so it also tests rejection of truncated input.

These shapes can interact. A deep structure may also branch, and a reference may resolve to a wide value. JSON Schema branching and regular expression matching provide further sources of expensive work. We retain these cases even where they do not fit a simple shared-object graph.

Table~\ref{tab:shape-examples} relates these shapes to reported vulnerabilities and research. The aliasing examples include the classic billion laughs attack in \emph{libxml2} (CVE-2003-1564).

\begin{table}[ht]
  \centering
  \caption{Input shapes, example CVEs with their ecosystem or language, and related research. Links point to NVD records. Citations concern the mechanisms.}
  \label{tab:shape-examples}
  \begin{tabular}{@{}p{0.19\columnwidth}p{0.55\columnwidth}p{\dimexpr0.26\columnwidth-4\tabcolsep\relax}@{}}
    \hline
    shape & example CVEs & \raggedright related research \tabularnewline
    \hline
    Depth &
      \href{https://nvd.nist.gov/vuln/detail/CVE-2024-21907}{CVE-2024-21907} (.NET)\newline
      \href{https://nvd.nist.gov/vuln/detail/CVE-2024-34156}{CVE-2024-34156} (Go)\newline
      \href{https://nvd.nist.gov/vuln/detail/CVE-2025-53605}{CVE-2025-53605} (Rust) &
      \cite{rasheed2021caught,Wen2020MemLock} \\
    \hline
    Width &
      \href{https://nvd.nist.gov/vuln/detail/CVE-2011-3414}{CVE-2011-3414} (.NET)\newline
      \href{https://nvd.nist.gov/vuln/detail/CVE-2026-53539}{CVE-2026-53539} (Python)\newline
      \href{https://nvd.nist.gov/vuln/detail/CVE-2026-59870}{CVE-2026-59870} (JavaScript) &
      \cite{Crosby2003Complexity} \\
    \hline
    Aliasing &
      \href{https://nvd.nist.gov/vuln/detail/CVE-2003-1564}{CVE-2003-1564} (C)\newline
      \href{https://nvd.nist.gov/vuln/detail/CVE-2017-18640}{CVE-2017-18640} (Java)\newline
      \href{https://nvd.nist.gov/vuln/detail/CVE-2026-53550}{CVE-2026-53550} (JavaScript) &
      \cite{dietrich2017evil,rasheed2019laughter} \\
    \hline
    Declared length &
      \href{https://nvd.nist.gov/vuln/detail/CVE-2026-21452}{CVE-2026-21452} (Java)\newline
      \href{https://nvd.nist.gov/vuln/detail/CVE-2026-44375}{CVE-2026-44375} (.NET)\newline
      \href{https://nvd.nist.gov/vuln/detail/CVE-2026-115907}{CVE-2026-115907} (Rust) &
      \cite{Wen2020MemLock} \\
    \hline
  \end{tabular}
\end{table}

\subsection{Topology, Traversal and Trigger}
\label{sec:bg:ttt}

The static analysis follows the Topology--Traversal--Trigger (TTT) model.  A \emph{topology} is a composite type that can contain elements of its own type or a supertype. The association may be a field, an array, or a container type (list, set, hashtable, etc). This permits nested structures and shared children. 

A \emph{traversal} is a recursive method that receives such a composite and passes a child to a call in the same recursion cycle. A \emph{trigger} is a path from a selected public API to that traversal. Static reachability (i.e. callgraph analysis) produces candidate paths; execution must establish that an input can exercise paths. A trigger is a path that links an entry points (i.e. an API method of the loader library under analysis) to the recursion. 

TTT provides leads for constructing payloads. It does not prove excessive cost, establish application-level exploitability, or cover every mechanism above. We therefore combine it with \textit{porting}, \textit{format-specific reasoning}, and \textit{execution}. Those steps are described below.

\subsection{Attack Model}
\label{sec:threat}

The attacker controls bytes passed to a loader's public API. Depending on the format, these bytes are a document, schema, expression, or serialised data structure. Control of a schema or expression can require privileges that control of an ordinary document does not. We keep that distinction when assessing a case for disclosure. Some experiments also change a public limit setting to test its effect; those results apply to the stated configuration.

Parsers often form the boundary between untrusted bytes and application data~\cite{Sassaman2011Halting,Momot2016Seven}. Valid syntax does not imply affordable processing. Conversely, malformed input can still expose an allocation problem before rejection. The format specification may permit implementation limits. Section~9 of the JSON specification (RFC~8259) explicitly states~\cite{bray2017rfc}: ``An implementation may set limits on the maximum depth of nesting.'' It also permits limits on accepted text size, numeric range and precision, and the length and character contents of strings. A loader can therefore impose such limits while conforming to the specification.

\section{Methodology}
\label{sec:methods}

\begin{figure*}[t]
  \centering
  \includegraphics[width=\textwidth]{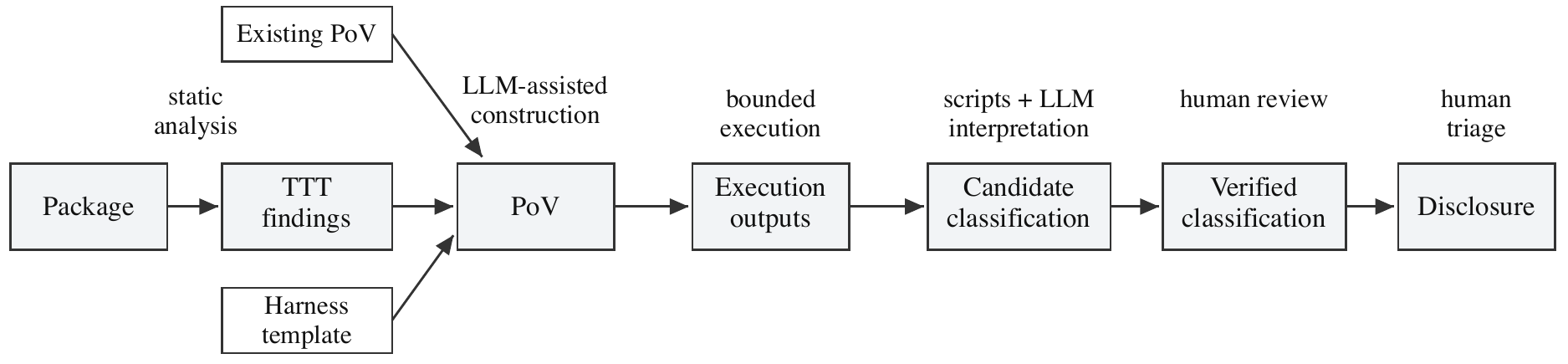}
  \caption{Workflow for payload construction, execution, review, and disclosure. Rectangles are artifacts. Labels name the analysis or reviewer. Existing PoVs and the harness template also feed construction.}
  \Description{A package is statically analysed into TTT findings. Findings, existing PoVs, and a template feed LLM-assisted PoV construction. Execution produces traces. Scripts and LLM assistance produce candidate classifications. Humans verify these and triage cases for disclosure.}
  \label{fig:pipeline}
\end{figure*}

Figure~\ref{fig:pipeline} shows the overall analysis pipeline. Static analysis supplies candidate traversals and entry points. Existing PoVs and a shared harness template provide further inputs to LLM-assisted construction. Execution produces traces for automated classification and LLM-assisted interpretation. Human review checks the input, the exercised API, and the proposed label. Researchers then select and prepare cases for disclosure.

The stages have different roles. Static analysis identifies code worth investigating. LLMs assist with code and trace interpretation. Execution supplies evidence of behaviour. Researchers check that evidence and make the final classification and disclosure decisions. A model suggestion or a static path alone is not counted as a resource-exhaustion result.

\subsection{Corpus}
\label{sec:methods:corpus}

We selected \NFormats{} format groups from serialisation, configuration, schema and linked data, query and expression languages, documents and media, templating, and markup. Table~\ref{tab:formats} lists the categories. We enumerated these domains first and then selected widely used formats within them. Template languages are counted as one group. The NuGet extension adds implementations within the existing groups.

\begin{table}[ht]
\centering
\footnotesize
\caption{The \NFormats{} format groups by category. Templating lists the studied engines and counts as one group.}
\label{tab:formats}
\begin{tabular}{@{}lp{0.60\columnwidth}@{}}
\hline
Category & Formats \\
\hline
Serialisation & ASN.1, CBOR, Ion, \emph{Kryo}, MessagePack, Pickle, Protobuf \\
Configuration & HOCON, JSON5, TOML, YAML \\
Schema and linked data & JSON Schema, JSON-LD \\
Query and expression & EL, GraphQL, Regex, XSLT/XPath \\
Document and media & ODF, OOXML, PDF, SVG, TTF \\
Templating & \raggedright \emph{FreeMarker}, Go \emph{text/template}, \emph{Handlebars}, \emph{Jinja2}, \emph{Pongo2}, \emph{Velocity}, \emph{Fluid.Core}, \emph{Handlebars.Net}, \emph{Scriban}, \emph{MiniJinja}, \emph{Mustache}, \emph{TinyTemplate}, \emph{Upon}, \emph{Latte}, \emph{Twig}, \emph{Liquid}, \emph{Tera}, \emph{Plates}, \emph{Smarty} \tabularnewline
Markup & Markdown \\
\hline
\end{tabular}
\end{table}

For each format we selected loaders in Maven, PyPI, npm, Go, crates.io (Rust), and Packagist (PHP) where implementations were available. The initial selection criteria were at least 100 GitHub stars or an ecosystem-specific usage threshold: 10,000 weekly npm downloads, 10,000 monthly PyPI downloads, 50 dependent Maven artifacts, 50 importing Go packages, 30,000 crates.io downloads over the preceding 90 days, or 10,000 monthly Packagist downloads. We extended coverage to .NET with \NLoadersNuGet{} loaders from NuGet packages and runtime libraries. We pinned the studied versions. Some formats have no suitable loader library in every ecosystem.

The Rust and PHP results use a uniform sweep of applicable depth, width, aliasing, and declared-length cases. It covers \NLoadersRust{} Rust loaders and \NLoadersPHP{} PHP loaders. We retain refusals and runs that reach a harness budget alongside resource failures. These extensions add implementations within the existing format groups.

The corpus contains \NPayloads{} attempted instances for \NLoaders{} loaders. Of these, \NExecutedPayloads{} exercised \NExecutedLoaders{} loaders; \NSetupFailures{} attempts failed during build or consumer setup. These failures remain in the corpus and tables as separate outcomes. Membership and classifications come from \texttt{reviewed.csv}. Output reports supply the format and instance paths, and provenance files supply construction origins. Unreviewed reports do not enter the counts.

\subsection{Static Analysis}
\label{sec:methods:sa}

Each analyzer takes a target library and selected public entry points, i.e. API methods. It reports composite types, recursive methods, and traversals reachable from those entry points. Reports include concrete type and method names to guide construction of an input and a driver. Each experiment stores a text report and JSON findings.

The Java implementation is the reference. It runs on bytecode using \emph{Soot}'s~\cite{vallee1999soot} fast class-hierarchy analysis (CHA) to build the call graph~\cite{dean1995optimization}. A structural, intraprocedural flow check follows values from composite parameters to recursive-call arguments. This is an approximation of the original field-sensitive points-to formulation.

We then used LLM-based coding agents to assist with ports of the analysis to the other ecosystems. The ports keep the three analysis stages and a common reporting interface, but use different program models. The JavaScript implementation uses \emph{Jelly}'s call graph~\cite{laursen2024approximate} and a \emph{Babel}-based check for recursive descent through receiver or parameter values. Python uses an AST-based call graph with optional \emph{PyCG} augmentation~\cite{salis2021pycg}. Its current source is a reconstruction; archived findings record the outputs used for the study. Go uses SSA and variable-type analysis (VTA)~\cite{sundaresan2000practical}. It also examines writes to child fields for possible sharing and follows input-derived indices into recursive processing of byte buffers.

The Rust analyzer uses a \texttt{rustc} driver. It operates on the compiler's mid-level intermediate representation (MIR) and type information. It approximates trait and \texttt{dyn} dispatch with CHA. The PHP analyzer builds a call graph from the \emph{php-parser} AST. It uses CHA for dynamic dispatch and intraprocedural type tracking to infer variable types.

The .NET implementation reads compiled assemblies with \emph{Mono.Cecil}. It detects composite types through fields, arrays, generic collections, and one intermediate holder. A CHA call graph identifies recursive methods and paths from selected public APIs. An intraprocedural flow check tracks descent from composite arguments through the IL operand stack and local variables into recursive calls. Delegate targets are approximated from method-address instructions. The analysis reads restored assemblies rather than library source and emits the same text and JSON reports as the other implementations.

These implementations provide related leads, but no precision guarantees. We confirm predicted behaviour through creating and exercising payloads in the next steps.

\subsection{Payload Construction}
\label{sec:methods:payloads}

A \emph{proof of vulnerability} (PoV) is a runnable driver that combines a payload generator, a call to the loader's public API, and an execution harness. Each PoV has two format-specific parts. A generator $g(n)$ creates an input at level $n$. A consumer $c(n)$ calls the loader's public API with this input. The shared harness supplies escalation, logging, and termination. Listing~\ref{lst:harness} shows the simplified harness template for Java. Coding agents use type names, traversals, entry paths, format rules, and library source to connect the generated structure to the operation under test when constructing PoV.

We use three construction strategies. A TTT-based instance encodes a structure linked to a named static finding. A ported instance translates an existing PoV to another loader or ecosystem. For an independently proposed instance, we prompt the LLM to suggest payloads without guidance from static-analysis findings. The four shapes in Section~\ref{sec:shapes} guide the choice of parameter. Depth adds nesting levels; width adds entries; aliasing adds layers of shared references; declared-length probes set an oversized count or byte length in the header. This value may be fixed rather than escalated. These probes extend beyond TTT's traversal model through format-aware construction and porting. 

LLM-based coding agents (Claude Opus) assisted with generators, drivers built from the harness template, and ports of both experiments and analyzers. They also assisted with interpreting outputs. Researchers executed and inspected the resulting instances. A parse error could expose a malformed generator rather than a resource guard. We checked the generated bytes and API calls to distinguish malformed inputs from loader refusals. A rejection is retained when it is the behaviour the experiment is intended to test, including rejection of a declared length larger than the available data.

This is an assisted workflow with human intervention. We do not treat the model's explanation as proof that the payload reaches a traversal. The execution report and the reviewed evidence support that claim. The study does not isolate the model's contribution or compare it with an unaided baseline.

\subsection{Execution and Resource Budgets}
\label{sec:methods:execution}

The harness starts at $n=1$ and increases $n$. It logs the level before generation and consumption, so a crash or hang still identifies the last attempted input. It records input size and separate generation and consumption times. Fatal resource signals terminate the run. Other exceptions are recorded with a bounded trace, and escalation continues. An independent watchdog stops the process at 60 seconds, including when a synchronous library call does not return. Listing~\ref{lst:harness} summarises the protocol.

\begin{lstlisting}[float=t, caption={Simplified harness template. The watchdog is independent of the consuming call. Platform-specific harnesses preserve fatal signals and record ordinary rejections.}, label={lst:harness}, language=Java, basicstyle=\scriptsize\ttfamily, commentstyle=\ttfamily, numbers=left, numbersep=4pt, xleftmargin=12pt]
startWatchdog(60_000);
for (int n = 1; ; n++) {
  reportStarted(n);
  try {
    byte[] input = generate(n);
    long start = now();
    consume(input); // public API of the pinned loader
    report(n, input.length, now() - start);
  } catch (Exception rejection) {
    reportBoundedTrace(n, rejection);
  }
}
\end{lstlisting}

Each instance is a standalone project in the ecosystem-specific format (Maven, npm, etc). Ecosystem-specific scripts execute the instances serially and write one report per run under \texttt{outputs/<ecosystem>/}. The report retains timing samples, the terminal signal, and bounded exception evidence. Listing~\ref{lst:pyhocon-blowout} shows a simplified example of the captured output. We classify the run from that report rather than from its exit code alone.

\begin{lstlisting}[caption={Captured substitution-bomb trace for \emph{pyhocon} 0.3.63. Values are in microseconds.}, label={lst:pyhocon-blowout}, basicstyle=\footnotesize\ttfamily, columns=fullflexible, breaklines=true, breakatwhitespace=true, keepspaces=true]
input at level 30 is 562 bytes, generated in 10ms and consumed in 219,424ms
input at level 31 is 581 bytes, generated in 10ms and consumed in 350,212ms
input at level 32 is 600 bytes, generated in 13ms and consumed in 1,589,270ms
input at level 33 is 619 bytes, generated in 32ms and consumed in 4,692,807ms
input at level 34 is 638 bytes, generated in 24ms and consumed in 15,362,848ms
input at level 35 is 657 bytes, generated in 87ms and consumed in 33,652,496ms
...
timeout reached
reached level 36
\end{lstlisting}

The runner defaults are 8\,GiB for the JVM heap, 8192\,MiB for V8 old space, and an 8\,GiB Python address-space limit where the operating system enforces it. The Python limit is ineffective on macOS. Node workers use a 1\,MiB stack limit; JVM stack settings otherwise use the default. Go uses a watchdog that aborts above 4\,GiB of live heap. We retain those aborts in the memory-exhaustion category, but distinguish them from a runtime out-of-memory error: they demonstrate crossing the harness budget, not that the runtime failed to allocate.

Rust runs with an 8\,GiB address-space limit and an 8\,MiB stack limit, enforced by the operating system. PHP uses a 128\,MB memory limit, matching the stock \texttt{php.ini} default~\footnote{\url{https://www.php.net/manual/en/ini.core.php}}.

The .NET harness targets .NET 10. Its worker has a 1\,MiB stack, and the runner sets an 8192\,MiB managed-heap limit through \texttt{DOTNET\_GCHeapHardLimit}. A stack overflow aborts the process; the report retains the diagnostic or exit status. A separate watchdog enforces the 60-second deadline, with an external deadline five seconds later if the harness stalls. Build and linkage failures are recorded separately. These settings and their overrides are recorded in \texttt{paper/pinning.md}. The limits are not identical across ecosystems.

The imported Rust and PHP runs use a doubling schedule for the input parameter, with input-size caps of 128\,MiB and 64\,MiB respectively. Their archived reports retain the terminal signal and a summary of the run, but not the per-level timing samples. These reports therefore provide less timing evidence than the captures from the shared harness.

\subsection{Classification and Human Review}
\label{sec:methods:signals}

We distinguish stack overflow, out-of-memory, time blowup, domain error, timeout, and other error. The last category retains build and linkage failures, which provide no result about the loader's resource behaviour. A domain error is a rejection or verdict raised by the loader or one of its dependencies. Such errors commonly signal a violated bound or malformed input, including a forbidden cycle. Loaders can use types from the ecosystem's standard library, such as Java's \texttt{Illegal\-Argument\-Exception} or .NET's \texttt{Argument\-Exception}, or define their own exception or error types. These checks often enforce API preconditions and are a common form of defensive programming practices~\cite[Items~49 and~70]{bloch2018effective},~\cite[Chapter~8]{mcconnell2004code}.
A timeout records a run that reached a harness budget without a reviewed exhaustion signal. For the Rust and PHP sweep, this also includes runs that completed through the input-size cap. It is not itself evidence of superlinear work or proof that the loader is safe. Listing~\ref{lst:pyhocon-blowout} illustrates why the time series matters. Growth must be inferred from the recorded consumption times across input levels.

Scripts assign initial labels from the trace and signal markers. For time blowups, the automated pass fits log consumption time against level. It requires at least four positive timing samples, growth of at least $1.3\times$ per level, and $R^2\geq0.90$. This is a screening rule for exponential growth in the chosen parameter. It is not a general test for all superlinear algorithms. The reviewed category can differ after inspection of the trace and mechanism. Listing~\ref{lst:pyhocon-blowout} provides an example of exponential growth in the recorded consumption times.

LLM assistance supported interpretation of outputs and candidate classifications. Each record was reviewed by one author. Different authors reviewed different records. The reviewer checked the category against the report and stack trace, including whether the failure occurred during generation or consumption. The review also considered who raised the error, whether it named an actual guard, and whether expensive work preceded a rejection. Final labels are stored in \texttt{reviewed.csv} with review metadata including cryptographic hashes of the reviewed analysis reports. All reported counts use these labels.


\subsection{Provenance}
\label{sec:methods:provenance}

Each instance has a \texttt{provenance.json} stamp. The kind is \texttt{ttt}, \texttt{ported}, or \texttt{manual}. A TTT stamp links to the analysis report and can name the relevant finding. A ported stamp links to the source instance. The legacy key \texttt{manual} denotes independent LLM suggestions. We prompted the LLM to propose payloads without guidance from static-analysis findings, and recorded their origin in a note. LLMs also assisted the other construction strategies. Table~\ref{tab:provenance} gives the counts.

\begin{table}[!ht]
\centering
\footnotesize
\caption{Provenance of the \NPayloads{} instances by ecosystem. The categories distinguish guidance from static findings, porting, and independent LLM suggestions.}
\label{tab:provenance}
\begin{tabular}{lrrrr}
\hline
 & TTT & Ported & LLM-proposed & All \\
\hline
Maven & \NProv{mvn}{Ttt} & \NProv{mvn}{Ported} & \NProv{mvn}{Manual} & \NProv{mvn}{Total} \\
PyPI & \NProv{pypi}{Ttt} & \NProv{pypi}{Ported} & \NProv{pypi}{Manual} & \NProv{pypi}{Total} \\
npm & \NProv{npm}{Ttt} & \NProv{npm}{Ported} & \NProv{npm}{Manual} & \NProv{npm}{Total} \\
Go & \NProv{go}{Ttt} & \NProv{go}{Ported} & \NProv{go}{Manual} & \NProv{go}{Total} \\
NuGet & \NProv{nuget}{Ttt} & \NProv{nuget}{Ported} & \NProv{nuget}{Manual} & \NProv{nuget}{Total} \\
Rust & \NProv{rust}{Ttt} & \NProv{rust}{Ported} & \NProv{rust}{Manual} & \NProv{rust}{Total} \\
PHP & \NProv{php}{Ttt} & \NProv{php}{Ported} & \NProv{php}{Manual} & \NProv{php}{Total} \\
\hline
All & \NProv{all}{Ttt} & \NProv{all}{Ported} & \NProv{all}{Manual} & \NProv{all}{Total} \\
\hline
\end{tabular}
\end{table}

The experiment layout is \path{experiments/<format>/<ecosystem>/<library>/}, with analysis outputs and a directory for each instance. Together, the generator, version pin, provenance, execution report, and reviewed category allow a reader to inspect the basis of a result.

\subsection{Disclosure}
\label{sec:methods:disclosure}

Before reporting, we checked whether untrusted input could reach the API in a plausible use and whether the case was already known. We considered enabled controls, documented assumptions, and whether the payload bypassed a guard. Reports used the project's security address or private advisory route where available. Public issues were used where no private route was available and the security implications were already documented as out of scope. The outcome table distinguishes reports sent upstream from cases that were never sent.

\section{Results}
\label{sec:results}

We attempted \NPayloads{} payload instances across \NLoaders{} loaders, \NFormats{} format groups, and \NEcosystems{} ecosystems. Of these, \NExecutedPayloads{} exercised \NExecutedLoaders{} loaders. The \NSetupFailures{} setup failures were in NuGet: \emph{SixLabors.Fonts} required a licence to build, and \emph{Svg} could not initialise its native GDI+ dependency. They provide no evidence of resource exhaustion or successful protection. The results address the three objectives in Section~\ref{sec:intro}. All counts use the reviewed categories. Disclosure outcomes refer to the recorded upstream exchanges, not a fresh assessment of the latest releases.

\subsection{Observed Signals (O1)}
\label{sec:results:signals}

Table~\ref{tab:signals-by-eco} gives the signal counts by ecosystem. The \NExhaust{} resource-exhaustion cases comprise \NSOE{} stack overflows, \NBlowout{} time blowups, and \NOOM{} memory-exhaustion cases. They affect \NExhLoaders{} of \NLoaders{} loaders and \NExhFormats{} of \NFormats{} format groups. A further \NDomain{} runs produced domain errors, and \NTimeout{} reached a harness budget without a reviewed exhaustion signal.

\begin{table}[!ht]
\centering
\caption{Reviewed signals by ecosystem. \textsc{soe} is StackOverflowError or the equivalent, \textsc{oom} out-of-memory, Blowup a reviewed time-blowup label. Other records setup failures and other runtime errors. Runs includes these attempts and timeouts, so it is not a row sum.}
\label{tab:signals-by-eco}
\begin{tabular}{lrrrrrr}
\hline
 & \textsc{soe} & \textsc{oom} & Blowup & Domain & Other & Runs \\
\hline
Maven & \NSig{mvn}{SOE} & \NSig{mvn}{OOM} & \NSig{mvn}{Blowout} & \NSig{mvn}{Domain} & \NSig{mvn}{Other} & \NSig{mvn}{Total} \\
PyPI & \NSig{pypi}{SOE} & \NSig{pypi}{OOM} & \NSig{pypi}{Blowout} & \NSig{pypi}{Domain} & \NSig{pypi}{Other} & \NSig{pypi}{Total} \\
npm & \NSig{npm}{SOE} & \NSig{npm}{OOM} & \NSig{npm}{Blowout} & \NSig{npm}{Domain} & \NSig{npm}{Other} & \NSig{npm}{Total} \\
Go & \NSig{go}{SOE} & \NSig{go}{OOM} & \NSig{go}{Blowout} & \NSig{go}{Domain} & \NSig{go}{Other} & \NSig{go}{Total} \\
NuGet & \NSig{nuget}{SOE} & \NSig{nuget}{OOM} & \NSig{nuget}{Blowout} & \NSig{nuget}{Domain} & \NSig{nuget}{Other} & \NSig{nuget}{Total} \\
Rust & \NSig{rust}{SOE} & \NSig{rust}{OOM} & \NSig{rust}{Blowout} & \NSig{rust}{Domain} & \NSig{rust}{Other} & \NSig{rust}{Total} \\
PHP & \NSig{php}{SOE} & \NSig{php}{OOM} & \NSig{php}{Blowout} & \NSig{php}{Domain} & \NSig{php}{Other} & \NSig{php}{Total} \\
\hline
All & \NSig{all}{SOE} & \NSig{all}{OOM} & \NSig{all}{Blowout} & \NSig{all}{Domain} & \NSig{all}{Other} & \NSig{all}{Total} \\
\hline
\end{tabular}
\end{table}

\begin{table}[!ht]
\centering
\footnotesize
\caption{Signals by format, ordered by number of runs. Columns as in Table~\ref{tab:signals-by-eco}, with timeouts also shown. Other records setup failures and other runtime errors. Runs is the row sum, including these attempts.}
\label{tab:signals-by-format}
\begin{tabular}{lrrrrrrr}
\hline
Format & \textsc{soe} & \textsc{oom} & Blowup & Timeout & Domain & Other & Runs \\
\hline
Templating & \NSigFmt{Templating}{SOE} & \NSigFmt{Templating}{OOM} & \NSigFmt{Templating}{Blowout} & \NSigFmt{Templating}{Timeout} & \NSigFmt{Templating}{Domain} & \NSigFmt{Templating}{Other} & \NSigFmt{Templating}{Total} \\
JSON Schema & \NSigFmt{JSONSchema}{SOE} & \NSigFmt{JSONSchema}{OOM} & \NSigFmt{JSONSchema}{Blowout} & \NSigFmt{JSONSchema}{Timeout} & \NSigFmt{JSONSchema}{Domain} & \NSigFmt{JSONSchema}{Other} & \NSigFmt{JSONSchema}{Total} \\
YAML & \NSigFmt{YAML}{SOE} & \NSigFmt{YAML}{OOM} & \NSigFmt{YAML}{Blowout} & \NSigFmt{YAML}{Timeout} & \NSigFmt{YAML}{Domain} & \NSigFmt{YAML}{Other} & \NSigFmt{YAML}{Total} \\
ASN.1 & \NSigFmt{ASN1}{SOE} & \NSigFmt{ASN1}{OOM} & \NSigFmt{ASN1}{Blowout} & \NSigFmt{ASN1}{Timeout} & \NSigFmt{ASN1}{Domain} & \NSigFmt{ASN1}{Other} & \NSigFmt{ASN1}{Total} \\
CBOR & \NSigFmt{CBOR}{SOE} & \NSigFmt{CBOR}{OOM} & \NSigFmt{CBOR}{Blowout} & \NSigFmt{CBOR}{Timeout} & \NSigFmt{CBOR}{Domain} & \NSigFmt{CBOR}{Other} & \NSigFmt{CBOR}{Total} \\
EL & \NSigFmt{EL}{SOE} & \NSigFmt{EL}{OOM} & \NSigFmt{EL}{Blowout} & \NSigFmt{EL}{Timeout} & \NSigFmt{EL}{Domain} & \NSigFmt{EL}{Other} & \NSigFmt{EL}{Total} \\
Markdown & \NSigFmt{Markdown}{SOE} & \NSigFmt{Markdown}{OOM} & \NSigFmt{Markdown}{Blowout} & \NSigFmt{Markdown}{Timeout} & \NSigFmt{Markdown}{Domain} & \NSigFmt{Markdown}{Other} & \NSigFmt{Markdown}{Total} \\
GraphQL & \NSigFmt{GraphQL}{SOE} & \NSigFmt{GraphQL}{OOM} & \NSigFmt{GraphQL}{Blowout} & \NSigFmt{GraphQL}{Timeout} & \NSigFmt{GraphQL}{Domain} & \NSigFmt{GraphQL}{Other} & \NSigFmt{GraphQL}{Total} \\
MessagePack & \NSigFmt{MessagePack}{SOE} & \NSigFmt{MessagePack}{OOM} & \NSigFmt{MessagePack}{Blowout} & \NSigFmt{MessagePack}{Timeout} & \NSigFmt{MessagePack}{Domain} & \NSigFmt{MessagePack}{Other} & \NSigFmt{MessagePack}{Total} \\
SVG & \NSigFmt{SVG}{SOE} & \NSigFmt{SVG}{OOM} & \NSigFmt{SVG}{Blowout} & \NSigFmt{SVG}{Timeout} & \NSigFmt{SVG}{Domain} & \NSigFmt{SVG}{Other} & \NSigFmt{SVG}{Total} \\
OOXML & \NSigFmt{OOXML}{SOE} & \NSigFmt{OOXML}{OOM} & \NSigFmt{OOXML}{Blowout} & \NSigFmt{OOXML}{Timeout} & \NSigFmt{OOXML}{Domain} & \NSigFmt{OOXML}{Other} & \NSigFmt{OOXML}{Total} \\
PDF & \NSigFmt{PDF}{SOE} & \NSigFmt{PDF}{OOM} & \NSigFmt{PDF}{Blowout} & \NSigFmt{PDF}{Timeout} & \NSigFmt{PDF}{Domain} & \NSigFmt{PDF}{Other} & \NSigFmt{PDF}{Total} \\
Protobuf & \NSigFmt{Protobuf}{SOE} & \NSigFmt{Protobuf}{OOM} & \NSigFmt{Protobuf}{Blowout} & \NSigFmt{Protobuf}{Timeout} & \NSigFmt{Protobuf}{Domain} & \NSigFmt{Protobuf}{Other} & \NSigFmt{Protobuf}{Total} \\
TOML & \NSigFmt{TOML}{SOE} & \NSigFmt{TOML}{OOM} & \NSigFmt{TOML}{Blowout} & \NSigFmt{TOML}{Timeout} & \NSigFmt{TOML}{Domain} & \NSigFmt{TOML}{Other} & \NSigFmt{TOML}{Total} \\
JSON-LD & \NSigFmt{json-ld}{SOE} & \NSigFmt{json-ld}{OOM} & \NSigFmt{json-ld}{Blowout} & \NSigFmt{json-ld}{Timeout} & \NSigFmt{json-ld}{Domain} & \NSigFmt{json-ld}{Other} & \NSigFmt{json-ld}{Total} \\
Ion & \NSigFmt{Ion}{SOE} & \NSigFmt{Ion}{OOM} & \NSigFmt{Ion}{Blowout} & \NSigFmt{Ion}{Timeout} & \NSigFmt{Ion}{Domain} & \NSigFmt{Ion}{Other} & \NSigFmt{Ion}{Total} \\
TTF & \NSigFmt{TTF}{SOE} & \NSigFmt{TTF}{OOM} & \NSigFmt{TTF}{Blowout} & \NSigFmt{TTF}{Timeout} & \NSigFmt{TTF}{Domain} & \NSigFmt{TTF}{Other} & \NSigFmt{TTF}{Total} \\
XSLT/XPath & \NSigFmt{XSLT-XPath}{SOE} & \NSigFmt{XSLT-XPath}{OOM} & \NSigFmt{XSLT-XPath}{Blowout} & \NSigFmt{XSLT-XPath}{Timeout} & \NSigFmt{XSLT-XPath}{Domain} & \NSigFmt{XSLT-XPath}{Other} & \NSigFmt{XSLT-XPath}{Total} \\
Regex & \NSigFmt{Regex}{SOE} & \NSigFmt{Regex}{OOM} & \NSigFmt{Regex}{Blowout} & \NSigFmt{Regex}{Timeout} & \NSigFmt{Regex}{Domain} & \NSigFmt{Regex}{Other} & \NSigFmt{Regex}{Total} \\
HOCON & \NSigFmt{HOCON}{SOE} & \NSigFmt{HOCON}{OOM} & \NSigFmt{HOCON}{Blowout} & \NSigFmt{HOCON}{Timeout} & \NSigFmt{HOCON}{Domain} & \NSigFmt{HOCON}{Other} & \NSigFmt{HOCON}{Total} \\
ODF & \NSigFmt{ODF}{SOE} & \NSigFmt{ODF}{OOM} & \NSigFmt{ODF}{Blowout} & \NSigFmt{ODF}{Timeout} & \NSigFmt{ODF}{Domain} & \NSigFmt{ODF}{Other} & \NSigFmt{ODF}{Total} \\
JSON5 & \NSigFmt{JSON5}{SOE} & \NSigFmt{JSON5}{OOM} & \NSigFmt{JSON5}{Blowout} & \NSigFmt{JSON5}{Timeout} & \NSigFmt{JSON5}{Domain} & \NSigFmt{JSON5}{Other} & \NSigFmt{JSON5}{Total} \\
Pickle & \NSigFmt{Pickle}{SOE} & \NSigFmt{Pickle}{OOM} & \NSigFmt{Pickle}{Blowout} & \NSigFmt{Pickle}{Timeout} & \NSigFmt{Pickle}{Domain} & \NSigFmt{Pickle}{Other} & \NSigFmt{Pickle}{Total} \\
\emph{Kryo} & \NSigFmt{Kryo}{SOE} & \NSigFmt{Kryo}{OOM} & \NSigFmt{Kryo}{Blowout} & \NSigFmt{Kryo}{Timeout} & \NSigFmt{Kryo}{Domain} & \NSigFmt{Kryo}{Other} & \NSigFmt{Kryo}{Total} \\
\hline
All & \NSig{all}{SOE} & \NSig{all}{OOM} & \NSig{all}{Blowout} & \NSig{all}{Timeout} & \NSig{all}{Domain} & \NSig{all}{Other} & \NSig{all}{Total} \\
\hline
\end{tabular}
\end{table}

Stack overflow is the most frequent exhaustion signal. It occurs in Java, Python, JavaScript, .NET, Rust, and PHP. The NuGet records add \NSig{nuget}{SOE}{} stack overflows, with no reviewed memory exhaustion or time blowup. No recorded Go run overflowed its stack. Go's goroutine stacks grow dynamically, but exhaustion would still be fatal and detectable by the runner. Its absence in this corpus does not show that Go loaders are immune to recursive resource attacks. Some Go cases instead reached the memory limits or showed time blowups.

All four out-of-memory cases observed in Go were watchdog aborts above 4\,GiB of live heap. The three Java cases raised \texttt{OutOfMemoryError}, but a closer inspection of the captured stack traces reveals different reasons. \emph{Networknt} exhausted Java heap space. \emph{MessagePack} requested an array larger than the VM limit, while HOCON expansion exceeded an array-length limit.  Thus the observed cases include both observed runtime failures and crossings of a harness budget.

The Rust records add \NSig{rust}{SOE}{} stack overflows, \NSig{rust}{OOM}{} memory exhaustions, and \NSig{rust}{Blowout}{} time blowups. The PHP records add \NSig{php}{SOE}{} stack overflows, \NSig{php}{OOM}{} memory exhaustions, and \NSig{php}{Blowout}{} time blowups. The sweep also records \NSig{rust}{Domain}{} domain errors in Rust and \NSig{php}{Domain}{} in PHP, all reviewed as bound-related refusals. These outcomes reflect the studied payloads and configured budgets, rather than a controlled comparison of the ecosystems.

The same format-level family can produce different outcomes. The MessagePack declared-array-length input reaches the memory category in Java and Go. Python and JavaScript loaders reject it with domain errors. CBOR declared-length strings are rejected in Java, Python, JavaScript, and Go, but the error may name a bound or report truncated data. The NuGet CBOR cases instead test nested arrays and yield domain errors. Some Protobuf loaders reject nested inputs at their enforced depths. Raising the recursion limit converts that refusal into a stack overflow in both Java and .NET.

\subsection{Failure Mechanisms (O1)}
\label{sec:results:mechanisms}

Table~\ref{tab:signals-by-format} shows where the signals occur. JSON Schema accounts for \NSigFmt{JSONSchema}{Blowout}{} of the \NBlowout{} blowups. Nested \texttt{anyOf}/\texttt{allOf} keywords make validators repeatedly explore branches. The nested-applicator cases affect Java, Python, and Go implementations. The Rust sweep also records a time blowup for a wide input in \emph{Boon}. In \NBlowDomain{} runs, all involving JSON Schema, excessive time and a validation error occurred together. Returning the correct verdict did not avoid the cost of computing it.

Several other cases follow the aliasing pattern. A composite TrueType glyph references child glyphs, allowing the same child to be reused~\cite{microsoft2024glyf}. The payload makes several components name the same earlier glyph. Repeated expansion produces blowups in Java \emph{FontBox} and Go \emph{sfnt}. The Go \emph{textlayout} and \emph{typesetting} cases cross the memory watchdog threshold.

YAML merge keys provide another reference path. The npm \emph{yaml} instance from Section~\ref{sec:example} expands repeated merge sources with exponential work. \emph{Kryo}'s \texttt{hashset-bomb} also produces a blowup. Its repeated work occurs in JDK collection processing, as in the original serialised-object attack~\cite{dietrich2017evil}.

HOCON substitutions resolve references after parsing. A value can concatenate two substitutions, as in Listing~\ref{lst:hocon-bomb}. Each level doubles the materialised value. The specification requires substitutions to be memoised~\cite{hocon}, which avoids resolving a reference repeatedly. It does not make the fully expanded result small. The Java \emph{typesafe-config} case reaches the memory category, while Python \emph{pyhocon} shows a time blowup.

\begin{lstlisting}[caption={HOCON substitution expansion. Each added level doubles the value; the shown root resolves to four copies of \texttt{x}.}, label={lst:hocon-bomb}, basicstyle=\footnotesize\ttfamily, numbers=left, numbersep=4pt, xleftmargin=12pt]
a0 : "x"
a1 : ${a0}${a0}
a2 : ${a1}${a1}
root : ${a2}
\end{lstlisting}

Two further mechanisms involve regex matching and declared lengths. A regex in a schema produces superlinear matching in Python \emph{jsonschema} and \emph{fastjsonschema}. A declared element count causes the MessagePack allocation cases in Java and Go, and in Rust \emph{msgpacker}. The latter requires no deep structure or shared graph. The short header is enough to trigger the allocation attempt.

Width also led to follow-up findings. In the earlier corpus, wide instances produced no memory or time-blowup signals. The Rust and PHP sweep adds both kinds of reviewed outcome for wide inputs. Source inspection of npm \emph{yaml} then exposed a quadratic duplicate-key scan: each insertion scans earlier keys. This led to further investigation of YAML and TOML uniqueness checks. The duplicate-key cases reported to npm \emph{yaml} and Go \emph{go-toml} were assessed with dedicated disclosure PoCs. The npm \emph{yaml} wide-mapping record remains a timeout. The disclosure findings do not add runs or change that label in Table~\ref{tab:signals-by-format}. The automated exponential-growth screen is not a general detector for quadratic work.

\subsection{Guards and Exposed Paths (O2)}
\label{sec:results:guards}

Table~\ref{tab:domain-by-eco} separates domain errors by reviewed cause. Of the \NDomain{} cases, \NDomBound{} name a bound, \NDomCycle{} reject a cycle, \NDomVerdict{} are validation verdicts, and \NDomInvalid{} reject malformed input. A further \NDomUnknown{} have no reviewed cause. This includes \NDom{nuget}{Unknown}{} NuGet records whose domain-error labels have no subtype. A bound named in an error is evidence of a refusal. Its effectiveness still depends on when it fires and what work it covers.

\begin{table}[!ht]
\centering
\caption{Domain errors by ecosystem. Bound is an enforced limit named in the error, Cycle a refused cycle, Verdict a correct rejection where the exception is the answer, Invalid a malformed payload, Undet.\ an exception whose basis we did not establish. Total is the row sum.}
\label{tab:domain-by-eco}
\begin{tabular}{lrrrrrr}
\hline
 & Bound & Cycle & Verdict & Invalid & Undet. & Total \\
\hline
Maven & \NDom{mvn}{Bound} & \NDom{mvn}{Cycle} & \NDom{mvn}{Verdict} & \NDom{mvn}{Invalid} & \NDom{mvn}{Unknown} & \NDom{mvn}{Total} \\
PyPI & \NDom{pypi}{Bound} & \NDom{pypi}{Cycle} & \NDom{pypi}{Verdict} & \NDom{pypi}{Invalid} & \NDom{pypi}{Unknown} & \NDom{pypi}{Total} \\
npm & \NDom{npm}{Bound} & \NDom{npm}{Cycle} & \NDom{npm}{Verdict} & \NDom{npm}{Invalid} & \NDom{npm}{Unknown} & \NDom{npm}{Total} \\
Go & \NDom{go}{Bound} & \NDom{go}{Cycle} & \NDom{go}{Verdict} & \NDom{go}{Invalid} & \NDom{go}{Unknown} & \NDom{go}{Total} \\
NuGet & \NDom{nuget}{Bound} & \NDom{nuget}{Cycle} & \NDom{nuget}{Verdict} & \NDom{nuget}{Invalid} & \NDom{nuget}{Unknown} & \NDom{nuget}{Total} \\
Rust & \NDom{rust}{Bound} & \NDom{rust}{Cycle} & \NDom{rust}{Verdict} & \NDom{rust}{Invalid} & \NDom{rust}{Unknown} & \NDom{rust}{Total} \\
PHP & \NDom{php}{Bound} & \NDom{php}{Cycle} & \NDom{php}{Verdict} & \NDom{php}{Invalid} & \NDom{php}{Unknown} & \NDom{php}{Total} \\
\hline
All & \NDom{all}{Bound} & \NDom{all}{Cycle} & \NDom{all}{Verdict} & \NDom{all}{Invalid} & \NDom{all}{Unknown} & \NDom{all}{Total} \\
\hline
\end{tabular}
\end{table}

Some refusals directly enforce a loader limit. \emph{SnakeYAML} reports a nesting-depth limit of 50. \emph{Protobuf}'s nested-group experiments also show that a default depth bound prevents the tested stack failure. Changing that setting changes the result. Such cases show why the API configuration belongs with the trace.

Other domain errors rely on the runtime. npm \emph{yaml} reports \texttt{YAMLParseError: Maximum call stack size exceeded} after catching the engine's stack error. That differs from checking depth before processing. Counting both as domain errors without inspecting their origin would obscure the difference between early rejection and exhaustion.

A guard can also cover the wrong shape. The Java and Python HOCON loaders reject substitution cycles but still fail on acyclic substitution expansion. \emph{Smol-toml} limits nesting, while the reported dot-scanning case takes a different path. \emph{Networknt} inherits \emph{Jackson}'s document-depth guard, yet nested schema applicators can consume excessive time or memory after parsing. A bound in a dependency does not cover all work in the calling library.

The YAML merge case is a more direct bypass. The default alias limit rejects ordinary alias expansion, but merge-source resolution reaches related work without the same accounting. Both inputs use references. The difference lies in the path that processes them. Testing a single representative alias bomb would miss this gap.

Declared lengths expose a separate issue. MessagePack requires collection headers to state the element count~\cite{msgpack-spec}. Allocating storage for that count before checking the available data can be expensive even when the input is immediately truncated. The Java and Go array cases were already known when assessed for disclosure. The Java report shows an array header alone causing \texttt{unpackValue()} to raise \texttt{OutOfMemoryError}.\footnote{\linkMsgpackJavaIssue{}} An independent report for Go \emph{msgpack} identifies two gaps: an incorrect flag check disables an allocation limit, while the interface-slice path allocates from the declared count without that cap.\footnote{\linkMsgpackGoIssue{}} These reports support the distinction between having a limit and applying it on every decoding path. We retain the cases as corpus observations and exclude them from new disclosures.

These results do not support a library-wide claim that a guard either exists or does not. Its default, path coverage, and timing all matter. A successful rejection in one family does not establish a bound on another family, and a validation verdict can follow expensive processing.

\subsection{Disclosure Outcomes (O3)}
\label{sec:results:disclosure}

Disclosure covered selected findings and was not exhaustive. We reported \NReported{} cases to \NReportedProjects{} projects. These cases include findings from the execution corpus and additional findings developed during follow-up investigation. The outcomes below describe only the cases sent upstream.

Table~\ref{tab:signals-by-eco} counts attempted payload instances. Several payloads can expose the same underlying defect and therefore need not lead to separate reports. The Java and Go MessagePack declared-length cases were already known and were not reported again. For \emph{Networknt}, the two schema-controlled corpus cases led to one follow-up report using a fixed schema and attacker-controlled instances. The disclosure totals also include stack-exhaustion reports and follow-up findings outside the execution corpus, such as the YAML and TOML uniqueness checks.

Table~\ref{tab:disclosure-outcomes} summarises the recorded outcomes. \NResponded{} cases drew a response. Maintainers accepted \NAcceptedVuln{} as vulnerabilities and \NAccepted{} as bugs without a vulnerability designation. They contested \NContested{}, identified \NDuplicate{} as a duplicate, and did not respond to \NNoResponse{}. The ``Bug'' column counts all \NBugAccepted{} defects accepted for action, including \NContestedBugAccepted{} whose security framing was disputed.

\begin{table}[!ht]
\centering
\caption{Upstream outcomes for the \NReported{} payloads reported to \NReportedProjects{} projects. Bug is the subset upstream accepted as a defect to fix, whether or not as a vulnerability. \NNotSent{} further payloads were not sent and are excluded.}
\label{tab:disclosure-outcomes}
\begin{tabular}{lrrr}
\hline
Outcome & Payloads & Projects & Bug \\
\hline
Accepted as vulnerability & \NOut{AcceptedVuln}{cases} & \NOut{AcceptedVuln}{projects} & \NOut{AcceptedVuln}{bug} \\
Accepted as bug & \NOut{Accepted}{cases} & \NOut{Accepted}{projects} & \NOut{Accepted}{bug} \\
Contested & \NOut{Contested}{cases} & \NOut{Contested}{projects} & \NOut{Contested}{bug} \\
Duplicate & \NOut{Duplicate}{cases} & \NOut{Duplicate}{projects} & \NOut{Duplicate}{bug} \\
No reply & \NOut{NoResponse}{cases} & \NOut{NoResponse}{projects} & \NOut{NoResponse}{bug} \\
\hline
All & \NReported{} & \NReportedProjects{} & \NBugAccepted{} \\
\hline
\end{tabular}
\end{table}

The \NAcceptedVuln{} accepted vulnerabilities include merge-alias expansion and duplicate-key scanning in npm \emph{yaml}, deeply nested expressions in \emph{DynamicExpresso.Core}, and a flat operator chain in Rust \emph{cel}. The \emph{cel} case bypasses a nesting-based recursion limit and overflows the stack.\footnote{\linkCelAdvisory{}} The merge-cycle case was contested. The release notes for version 2.9.0 also narrowed the library's guarantee about non-throwing behaviour on adversarial input.\footnote{\linkYamlRelease{}} Different mechanisms in the same library therefore produced different responses.

The \emph{Networknt} follow-up used a fixed schema and attacker-controlled instances. The maintainer confirmed exponential growth on both development branches, including with fail-fast and Boolean or flag output. Compact output reduced neither repeated evaluation nor internal error creation. The maintainer reproduced the growth at bounded depths without repeating our out-of-memory threshold.\footnote{\linkNetworkntIssue{}} Documentation and tests were followed by a merged implementation of evaluation-step and evaluation-depth limits. These shipped in 3.0.9 and raise \texttt{ValidationLimitExceededException} when exceeded. Both are opt-in and default to unlimited. They bound evaluation steps and schema frames, rather than all work within a keyword.\footnote{Implementation: \linkNetworkntPullRequest{}; release: \linkNetworkntRelease{}} This outcome adds a configurable control; upgrading alone does not enable it.

\emph{Kryo} accepted a documentation change explaining that \texttt{maxDepth} also limits deserialisation work. The change shipped in version 5.7.0.\footnote{\linkKryoCommit{}} The guidance now explicitly describes exponential work for some object graphs and advises callers to use the deepest graph their application expects.\footnote{\linkKryoDocumentation{}} The control already existed and default behaviour was unchanged. The accepted change made the mitigation clearer without enabling a new default protection.

\emph{Smol-toml} closed the dot-scanning report as a duplicate and identified an existing parser rewrite. The public commit replaces repeated searches in key parsing with a character-by-character state machine.\footnote{\linkSmolTomlCommit{}} Our follow-up measurements found that this removed the quadratic growth in the tested key families. The duplicate outcome therefore points to a concrete algorithm change. It does not add a newly accepted defect to the disclosure totals.

\emph{marked} declined the security framing but accepted a performance change for nested lists. The PR replaces repeated accumulation of raw strings with slices of the input. It was merged and shipped in 18.1.1.\footnote{PR: \linkMarkedPullRequest{}; release: \linkMarkedRelease{}} This follow-up concerns lists rather than the original blockquote experiment. Our measurements showed lower memory use on nested lists, but did not establish that exhaustion was eliminated. The outcome is a targeted performance improvement, not a general resource bound.

\emph{FontBox} also disputed the security implications but accepted a performance change. The reported case was fixed.\footnote{\linkFontboxIssue{}} The \emph{pypdf} nested-array and nested-dictionary reports were declined, with an invitation to contribute a performance improvement. These outcomes show that a defect being accepted, a fix being merged, and a vulnerability being recognised are distinct events. The follow-up changes described here do not alter the classifications of the pinned corpus runs.

\section{Discussion}
\label{sec:discussion}

\subsection{Resource Limits}

Limits on input shape protect only the work they actually constrain. A byte-size limit does not prevent an allocation from a short declared-length header. A cycle check does not stop expansion of an acyclic graph. A depth limit may leave repeated traversal within that limit expensive. The YAML merge case shows that even a guard for the right mechanism can miss a second path to it.

Listing~\ref{lst:pyhocon-blowout} shows the captured output of the \emph{pyhocon} substitution bomb. Each level adds only 19 bytes. From level 30 to level 35, the input grows from 562 to 657 bytes, while consumption time rises from about 0.22 to 33.65 seconds. The watchdog stops the run at level 36. The capture ends with a timeout, not an exception stack trace. Classifying only that terminal signal would miss the blowout visible in the timing samples.

Counting work or expanded output can provide a more direct limit. \emph{Expat}, for example, bounds amplification using both an output threshold and an output-to-input ratio.\footnote{\url{https://libexpat.github.io/doc/xml-security/}} Such limits still need defaults that suit the loader's use. Changing recursion to iteration can avoid stack exhaustion while leaving heap or CPU costs unresolved.

\subsection{Domain Errors and Recovery}

Rejecting excessive input through a documented domain error is desirable API behaviour. As discussed in Section~\ref{sec:methods:signals}, it makes a resource limit part of the loader's contract and gives clients a predictable failure to handle. Domain-error shares of reviewed attempts are \PctDomainMaven{}\% in Maven, \PctDomainPyPI{}\% in PyPI, \PctDomainNpm{}\% in npm, \PctDomainGo{}\% in Go, \PctDomainNuGet{}\% in NuGet, \PctDomainRust{}\% in Rust, and \PctDomainPHP{}\% in PHP (Table~\ref{tab:signals-by-eco}). Early refusal is preferable because it also avoids the work leading to exhaustion.

Translating a runtime signal into a library error is a useful fallback. Python \emph{pypdf} catches \texttt{RecursionError} in dictionary parsing and raises \texttt{PdfReadError}.\footnote{\url{https://github.com/py-pdf/pypdf/blob/6.14.2/pypdf/generic/_data_structures.py}} Listing~\ref{lst:wrapped-recursion} shows this error in the captured log. npm \emph{yaml} similarly reports a \texttt{YAMLParseError} containing the engine's stack-exhaustion message.\footnote{\url{https://github.com/eemeli/yaml/blob/v2.9.0/src/compose/compose-node.ts}} This gives clients a familiar error type without requiring them to anticipate each runtime signal. The wrapper is a recovery interface, rather than an early resource bound. In the \emph{pypdf} capture, repeated errors are logged and execution continues. Clients must also distinguish failure from partial results.

\begin{lstlisting}[caption={Simplified captured log for \emph{pypdf} 6.14.2. Repeated messages and intervening lines are omitted. The library error retains the underlying recursion signal; the driver continues until its watchdog.}, label={lst:wrapped-recursion}, basicstyle=\footnotesize\ttfamily, columns=fullflexible, breaklines=true, breakatwhitespace=true, keepspaces=true]
input at level 895 started
...
PdfReadError("RecursionError('maximum recursion depth exceeded')")
...
timeout reached
reached level 895
\end{lstlisting}

We encountered the same translation in Maven during disclosure follow-up. The \emph{Commons JEXL} evaluator catches \texttt{Stack\-Overflow\-Error} and constructs \texttt{JexlException.\allowbreak StackOverflow}.\footnote{\url{https://commons.apache.org/proper/commons-jexl/xref/org/apache/commons/jexl3/internal/Interpreter.html\#L784}} Listing~\ref{lst:jexl-stack-wrapper} shows the catch block. Its recorded parser instances instead let the raw error escape. This is a useful error-handling pattern whose coverage depends on the processing path, rather than a library-wide guarantee.

\begin{lstlisting}[float=t, caption={Error translation in the \emph{Commons JEXL} evaluator. Excerpt from \texttt{Interpreter.java}, starting at line 784. Subsequent catch blocks are omitted.}, label={lst:jexl-stack-wrapper}, language=Java, basicstyle=\footnotesize\ttfamily, columns=fullflexible, breaklines=true, breakatwhitespace=true, keepspaces=true]
} catch (final StackOverflowError xstack) {
    final JexlException xjexl = new JexlException.StackOverflow(node.jexlInfo(), "jvm", xstack);
    if (!isSilent()) {
        throw xjexl.clean();
    }
    // .. details omitted 
}
\end{lstlisting}

\subsection{Platform Backstops}

When neither the client nor the loader bounds processing, exhaustion reaches a platform backstop. The runtime may raise an error, abort the process, or leave termination to the operating system. These outcomes differ from a loader enforcing a stated input limit. For example, the recorded .NET stack failures abort the process, whereas Python and JavaScript can expose catchable recursion or stack errors. .NET documents that a runtime stack overflow cannot normally be caught and terminates the process by default.\footnote{\url{https://learn.microsoft.com/en-us/dotnet/api/system.stackoverflowexception}}

Java offers a narrower failure boundary. The JVM specification assigns each thread its own stack and requires \texttt{StackOverflowError} when its permitted size is exceeded. If the error remains uncaught, the affected thread terminates; the specification does not require termination of the whole JVM~\cite[Sections~2.5.2 and~2.10]{jvms2023}. A multithreaded server may therefore continue serving other requests. A framework may catch the error at a task boundary and retain the worker, or replace a worker that terminates. Java's fixed thread pool documents such replacement.\footnote{\url{https://docs.oracle.com/en/java/javase/21/docs/api/java.base/java/util/concurrent/Executors.html\#newFixedThreadPool(int)}} Survival does not make processing free. Failed requests consume CPU and cleanup work; replacing a worker adds creation and initialisation costs. This is exactly the cost utilisation of a thread pool is trying to avoid. Repeated failures can therefore degrade throughput even without stopping the JVM. The impact depends on request rate and server configuration; our standalone experiments do not measure that degradation.

Clients may also be unprepared for the error. Java's \texttt{Stack\-Overflow\-Error} is unchecked, and \texttt{catch (Exception)} does not catch it. The compiler requires neither a handler nor a declaration~\cite[Sections~11.1.1 and~11.2]{jls2023}. An enforced resource contract should instead expose a documented refusal. A checked exception requires clients to handle or declare it. A documented runtime exception, such as \texttt{Illegal\-Argument\-Exception}, also gives clients a clearer API contract, although it remains unchecked~\cite[Items~49 and~70]{bloch2018effective}. These interfaces are most useful when the loader rejects input before exhaustion, rather than expecting clients to recover from an already depleted resource.

Recovery also depends on which resource failed. On the JVM, \texttt{OutOfMemoryError} can mean a rejected oversized array or exhaustion of the heap shared by all threads~\cite{oracleOom}. Thread isolation does not isolate that heap. The Java API cautions applications against attempting to catch \texttt{Error}s~\cite{oracleErrorJava}.

Error handling can itself fail after exhaustion. In the \emph{Kryo} \texttt{object-chain} run, a stack overflow was followed by \texttt{NoClassDefFoundError}. The handler tried to initialise \texttt{StringBuffer} with too little stack remaining. Reading only the final exception would have obscured the resource failure. This case illustrates why trace review is needed after automated classification, as described in Section~\ref{sec:methods:signals}.

\subsection{Library and Application Responsibilities}

A resource-exhaustion trace identifies a cost and its cause. It does not, by itself, establish which party is responsible to prevent it. Useful evidence includes the loader's documented input assumptions, enabled guards, configurable limits, and the application's exposure to untrusted input. An explicit bound that is bypassed is stronger evidence of a library defect than silence about acceptable input cost. However, absence of a documented guarantee does not make the cost harmless.

Our disclosures show that maintainers distinguish performance defects from security vulnerabilities. \emph{FontBox} and \emph{marked} accepted changes while disputing the security framing. \emph{Kryo} documented an existing control while leaving its default unchanged. Links to the public issues, changes, and releases are provided in Section~\ref{sec:results:disclosure}. These outcomes are observations about the reported cases. They do not establish a general rule for assigning responsibility.

Applications can isolate loading in a worker and enforce an external budget. This limits damage when a loader fails. Libraries can reduce the cost of processing and state which controls are enabled by default. Both measures matter when libraries are chained: an application can reach \emph{FontBox} through \emph{PDFBox} or \emph{Tika} without calling \emph{FontBox} directly. Documentation and advisories should make resource-related changes visible to downstream users, including changes released as performance fixes.

Review capacity is another constraint on disclosure. Generating a report can be cheap, while checking its reproducer, reachability, and security impact still takes maintainer time. Stenberg's account of \emph{curl} describes substantial review effort spent on false reports in 2025~\cite{stenberg2025slops}. His later account describes a different pressure: more AI-assisted reports of higher quality can still overload maintainers~\cite{stenberg2026chaos}. Better detection therefore does not remove the bottleneck in verification, assessment, and repair. This can make obtaining a review harder, independently of whether a finding is ultimately accepted as a vulnerability.


\subsection{Recursion Beyond the Library Code}
We observed one unusual case that is specific to Rust. Recursion does not necessarily appear explicitly in the library code: Rust's automatic destruction of recursively structured values can itself introduce recursive execution. Consequently, a library may process deeply nested input iteratively and still exhaust the stack when the resulting value is later released.

The \emph{markdown} driver makes this boundary explicit: it prints \texttt{PARSED depth-ok, now dropping} before dropping the parsed tree. The current nested-blockquote capture contains this marker and is reviewed as a time blowup. It does not contain a stack-overflow diagnostic. We therefore retain the reviewed cost label without claiming that this run demonstrates a stack overflow during destruction.

A manual \texttt{Drop} implementation can dismantle the AST with an explicit worklist. This avoids recursive cleanup, although it does not by itself bound total processing cost.

\subsection{Limitations}
\label{sec:limitations}

The corpus is selected rather than sampled at random. Our counts describe the studied versions and payload families. They are not estimates of vulnerability prevalence across an ecosystem. A timeout without an exhaustion signal does not prove safety beyond the tested inputs or budget. The corpus includes two NuGet setup failures. Their inclusion records attempted coverage; it does not establish that those loaders were tested successfully.

Static analysis over-approximates calls and structural flow. It can report infeasible paths and miss behaviour in native code or dynamic dispatch. The Python analyzer in the current artifact is a reconstruction, with optional \emph{PyCG} augmentation. Its findings may differ from archived outputs. The provenance links preserve the findings used for individual instances.

LLM assistance and human judgement make the construction process partly dependent on researcher choices. The provenance categories identify the source of a payload, but do not measure the contribution of the model or the effort saved. We do not compare this workflow against unaided construction or claim an LLM detection rate.

Timing and failure thresholds depend on the host and runtime. The corpus has one recorded run per instance. Cases prepared for disclosure were reproduced, but the full corpus has no repeated-run confidence intervals. The Go memory watchdog uses a lower threshold than the managed-runtime settings, and Python's address-space cap is ineffective on macOS. Memory counts therefore do not provide a controlled comparison of runtime resilience. The Rust and PHP archives lack per-level timing samples. In particular, the \NSig{rust}{Blowout}{} Rust and \NSig{php}{Blowout}{} PHP time-blowup labels rely on the archived run summaries; their growth cannot be independently checked from these reports.

Signal interpretation and upstream outcomes also require judgement. Each classification was reviewed by one author. Different authors reviewed different records. A single review may still miss or misclassify a case. Disclosure outcomes concern a small, selected group of cases. They do not establish how maintainers would assess the remaining resource-exhaustion cases. Unanswered reports also provide no maintainer judgement.

\section{Related Work}
\label{sec:related}

\subsection{Composite Traversals and Resource Attacks}

Sp\"ath et al.'s \emph{SoK: XML Parser Vulnerabilities}~\cite{spath2016xml} is a close methodological precedent. It tests 30 XML parsers across six languages, including billion-laughs and quadratic-blowup attacks. It examines default configurations, parser-specific controls, and interactions between defences. This shows why testing a known attack and inspecting the enabled configuration belong together. Our study applies a similar comparison across format groups and ecosystems, using static traversal leads and parameterised payload families.

Seriot's \emph{Parsing JSON is a Minefield}~\cite{seriot2016minefield} compares JSON implementations and reports crashes when nesting exceeds their handling limits. Its companion \emph{JSONTestSuite}~\cite{seriotJSONTestSuite} distinguishes acceptance, rejection, crashes, and timeouts. These distinctions also matter for resource testing: a parser that rejects excessive depth behaves differently from one that crashes. We extend this distinction to the cost preceding a refusal and the shape constrained by a guard.

Crosby and Wallach~\cite{Crosby2003Complexity} demonstrate low-bandwidth attacks that trigger worst-case behaviour in common data structures by exploiting hash collisions. Fifield's non-recursive ZIP bomb~\cite{Fifield2019ZipBomb} reuses overlapping compressed data across archive entries. Its amplification within a single decompression pass illustrates why nesting limits alone may be insufficient.

Dietrich et al.'s \emph{Evil Pickles}~\cite{dietrich2017evil} describes three serialised object-graph attacks for programs running on the JVM. \emph{Turtles All the Way Down} exhausts the stack through unbounded recursion. It maps to \emph{depth} at the traversal level, although its original graph is cyclic. \emph{SerialDOS} and \emph{PufferFish} use \emph{aliasing} to turn compact graphs into exponential call trees. SerialDOS repeatedly computes hashes, consuming CPU until a watchdog timeout. PufferFish expands string representations, exhausting heap memory and causing out-of-memory errors.

Rasheed et al.~\cite{rasheed2019laughter,rasheed2021caught} study YAML expansion and introduce TTT for structured-data parsers. Their \emph{Doop}-based static analysis covered three Java libraries and three formats. We extend it across formats and ecosystems, comparing cost growth and guards with parameterised families.

WISE~\cite{burnim2009wise} uses symbolic execution on small inputs and generalises the results into generators for larger worst-case inputs. Badger~\cite{noller2018badger} combines fuzzing and symbolic execution to seek paths with higher resource costs. These methods address how to construct expensive inputs, rather than relying only on a terminal failure. SlowFuzz~\cite{Petsios2017SlowFuzz} uses evolutionary search guided by resource usage. PerfFuzz~\cite{Lemieux2018PerfFuzz} retains inputs that increase execution counts at individual control-flow locations. Singularity~\cite{Wei2018Singularity} searches for input patterns that cause performance bugs.

HotFuzz~\cite{Blair2020HotFuzz} evolves Java objects to find costly library calls and generates standalone programs to reproduce them. SAFER~\cite{Chang2009InputsOfComa} identifies loops controlled by attacker input. CLARITY~\cite{Olivo2015StaticDetectionOfAsymptoticPerformance} detects redundant traversals.

Attouche et al.~\cite{Attouche2024JSONSchema} show that modern JSON Schema validation is PSPACE-complete in schema size because of dynamic references, but polynomial in instance size for a fixed schema. Our \texttt{anyOf}/\texttt{allOf} cases concern a different mechanism: repeated applicator evaluation in particular validators.

Davis et al.~\cite{Davis208ImpactOfReDoS} study ReDoS across npm and PyPI, including prevention and repair. Selective memoisation reduces repeated matching work~\cite{Davis2021UsingSelectiveMemoization}. Bhuiyan et al.~\cite{Bhuiyan2025ReDoSSoK} review deployed regex defences and stress the need to assess application-level exploitability. This also matters when interpreting our standalone loader failures.

Staicu and Pradel's \emph{Freezing the Web}~\cite{staicu2018freezing} connects vulnerable JavaScript libraries to deployed web servers. Their targeted requests demonstrate how expensive regex matching can block the event loop. This establishes an application-level impact that our standalone loader experiments do not measure.

Our structural leads guide payload construction. Format-driven and ported cases also cover mechanisms outside the heap-topology model. We compare guards, failures, and expensive verdicts without claiming complete detection or an advantage over fuzzing.

\subsection{Assisted Vulnerability Workflows}

DARPA's Cyber Grand Challenge used executable proofs of vulnerability (PoVs) to demonstrate flaws in challenge binaries~\cite{darpa2016cgcPov}. The later AI Cyber Challenge (AIxCC) combines automated vulnerability discovery and patching. Its rules require harness inputs that reproduce a crash in the target code, and distinguish vulnerability verification from patch evaluation~\cite[Sections~3.2--3.3]{darpa2025aixcc}. These programmes provide precedents for validating generated candidates through execution. Our PoVs also examine time and memory growth, which need not end in an immediate crash.

PoCGen~\cite{simsek2026pocgen} combines LLM interpretation of vulnerability reports with static taint paths and dynamic validation to generate exploits for npm packages. FaultLine~\cite{nitin2025faultline} is an LLM-agent workflow that reasons about source-to-sink paths and branch conditions, then refines PoVs using execution feedback. Its reasoning draws on program-analysis ideas without requiring language-specific static or dynamic analysis components. Both start from reports of known vulnerabilities. Our workflow instead uses static traversal findings, ported cases, and independent suggestions to investigate resource behaviour. Human review checks the resulting evidence and classification.

Akhoundali et al.~\cite{akhoundali2025eradicating} combine pattern search, static analysis, exploitation, LLM-assisted patching, and disclosure for a repeated path-traversal vulnerability across GitHub. Their study connects a code pattern to an executable security result and maintainer action. We study resource cost across formats and ecosystems. We do not automate a full detection-to-remediation process.

\subsection{Bounds and Maintainer Responses}

Resource specifications can state execution-time and memory limits. JML provides \emph{duration} and \emph{working\_space} clauses~\cite{leavens2008jml}, and type systems can infer resource bounds~\cite{hofmann2003static}. Our study does not prove such bounds. It tests concrete input families and inspects the controls that refuse or fail to constrain them.

Kaur et al.~\cite{kaur2025threat} report variation in how open-source projects assign security responsibility. Ding and Le Goues~\cite{ding2021empirical} find that timeouts and memory failures in OSS-Fuzz often remain unfixed and rarely receive CVEs. Our disclosures provide case-level evidence of a related distinction: maintainers may accept a performance defect while disputing its security classification. We preserve those outcomes separately rather than inferring responsibility from the runtime signal.

Liu et al.'s empirical preprint~\cite{liu2026copilot} examines AI involvement in open-source bug reporting and maintenance. It finds improving report validity over time. AI use for reproduction and diagnosis is associated with higher validity, while use for report writing is not. This cautions against treating AI involvement alone as a quality judgement. Our workflow similarly separates assisted construction from execution evidence and human verification. Our disclosure records do not establish whether AI use changed the likelihood of review or acceptance.

\section{Conclusion}
\label{sec:conclusion}

We studied resource consumption in \NLoaders{} loaders for \NFormats{} format groups across \NEcosystems{} ecosystems. Static analysis, LLM-assisted construction, and porting supplied payload families for bounded execution and human review. The \NPayloads{} attempts exposed \NExhaust{} resource-exhaustion failures in \NExhLoaders{} loaders. The cases included deep recursion, repeated expansion, expensive validation, and allocation from declared lengths.

Guards reduced cost when they covered the exercised path. Checks on a different shape, disabled limits, and runtime exceptions left important gaps. Of \NReported{} cases reported upstream, \NBugAccepted{} were accepted as defects and \NAcceptedVuln{} as vulnerabilities. These results support testing both guarded and unguarded paths, recording the actual cost before rejection, and making resource-related fixes visible to downstream users.

\bibliographystyle{ACM-Reference-Format}
\bibliography{refs}

\ifdefined\nobalance\nobalance\fi
\clearpage
\appendix
\section{Ethical Considerations}
\label{app:ethics}
The payloads demonstrate behaviours that can disrupt availability. Experiments invoke loader APIs in standalone drivers with time budgets and the resource controls described in Section~\ref{sec:methods:execution}. Before reporting a case, we checked plausible exposure to untrusted input and existing reports. We used project security contacts or private advisories where available. Public issues were used where no private route was available and the security implications were already documented as out of scope. 
The released generators support reproducibility but also make the attack structures available; this risk is part of the reason for reporting affected cases upstream.

\end{document}